\documentclass[aps,prc,twocolumn,showkeys,superscriptaddress]{revtex4-2}

\usepackage[colorlinks,allcolors={blue}]{hyperref}
\usepackage{natbib}
\usepackage{subfigure}
\usepackage{graphicx}
\usepackage{CJK}
\usepackage[table]{xcolor}
\usepackage[autostyle=true]{csquotes} 
\usepackage{url}
\usepackage{array}
\usepackage{makecell}
\usepackage{multirow}
\usepackage{amsmath}
\usepackage{hyperref}

\begin{document}

\title{Unified deep neural network for $\beta$-decay rates and $\beta$-delayed neutron emission probabilities}

\newcommand{\ahku}{   \affiliation{Department of Physics, The University of Hong Kong, Pokfulam, 999077, Hong Kong}}
\newcommand{\autokyo}{  \affiliation{Department of Physics, Graduate School of Science, The University of Tokyo, Tokyo 113-0033, Japan}}
\newcommand{\aRIKEN}{
\affiliation{RIKEN Center for Interdisciplinary Theoretical and Mathematical Sciences (iTHEMS), Wako 351-0198, Japan}}
\newcommand{\aJilin}{
\affiliation{College of Physics, Jilin University, Changchun 130012, China}}
\newcommand{\aAnhui}{
\affiliation{School of Physics, Anhui University, Hefei 230601, China}}
\newcommand{\aAust}{
\affiliation{School of Mechanics and Optoelectronic Physics, Anhui University of Science and Technology, Huainan 232001, China}}
\newcommand{\aSWU}{
\affiliation{School of Physical Science and Technology, Southwest University, Chongqing 400715, China}}
\newcommand{\aQNSI}{
\affiliation{Quark Nuclear Science Institute, The University of Tokyo, Tokyo 113-0033, Japan}}
\newcommand{\aUTokyoEngineer}{\affiliation{Department of Nuclear Engineering and Management, Graduate School of Engineering, The University of Tokyo, Tokyo 113-8656, Japan}}
\newcommand{\aRIKENNishina}{\affiliation{RIKEN Nishina Center for Accelerator-Based Science, Wako 351-0198, Japan}}

\author{To Chung Yiu}     \aSWU \ahku 
\author{Yanhua Lu}        \aJilin
\author{Jiyu Fang}        \aAust
\author{Tomoya Naito}     \aUTokyoEngineer \aRIKEN \aRIKENNishina
\author{Zhongming Niu}    \aAnhui
\author{Jian Li}          \aJilin
\author{Jenny Lee}        \ahku
\author{Haozhao Liang}    \autokyo \aQNSI \aRIKEN

\date{\today}

\begin{abstract}
A unified deep neural network for nuclear $\beta$-decay rates and $\beta$-delayed neutron emission probabilities is developed, based on the Gross theory of $\beta$ decay. Instead of directly learning from experimental data, the neural network is trained to predict the single-particle Gamow--Teller (GT) strength functions. Combined with the $\beta$-decay $Q$ values and neutron separation energies from the WS4 and FRDM12+DNN mass models, the framework provides improved predictions of $\beta$-decay properties consistently. The logarithmic root-mean-square deviations of $\beta$-decay rates are reduced from $0.661$ to $0.438$ and $0.450$, while those of $\beta$-delayed neutron emission probabilities decrease from $0.688$ to $0.554$ and $0.574$, respectively.
The present study opens a promising path toward a systematic and self-consistent description of nuclear inputs for astrophysical rapid-neutron-capture-process calculations.
\end{abstract}

\keywords{$\beta$-decay rate, $\beta$-delayed neutron emission probability, Gross theory, machine learning, deep neural network}

\maketitle

\section{Introduction}\label{Introduction}

Understanding the origin of elements is one of the longstanding goals in nuclear astrophysics. Light nuclei are synthesized through Big Bang nucleosynthesis and stellar burning, whereas most nuclei heavier than Fe are produced via the slow ($s$-) and rapid ($r$-) neutron-capture processes~\cite{Bertulani_2016, Horowitz_2019}.
Despite substantial progress in understanding the light-element production and the $s$-process, significant uncertainties remain in the astrophysical environments and nuclear properties relevant to the $r$-process~\cite{Horowitz_2019, Woosley_2002, K_ppeler_2011}. Reducing these uncertainties is crucial for quantitative descriptions of heavy-element nucleosynthesis.

In neutron-capture nucleosynthesis, nuclei grow in mass through successive neutron captures and $\beta$ decays. In the $r$-process, neutron captures occur on timescales much shorter than those of $\beta$ decay, leading to reaction paths that proceed through nuclei far from stability and even approach the neutron drip-line~\cite{Kajino_2019}. Despite being responsible for roughly half of the heavy elements beyond Fe, the $r$-process remains incompletely understood, and current models still struggle to reproduce the observed solar abundance pattern, especially for the region of $A>120$~\cite{Bertulani_2016, Horowitz_2019}. Accurate predictions of nuclear properties, particularly the $\beta$-decay half-lives $T_{1/2}$ and $\beta$-delayed neutron-emission probabilities $P_n$, are therefore crucial for reliable $r$-process calculations and for identifying its astrophysical origin.

As of 2020, experimental data on $\beta$-decay half-lives were available for $1113$ nuclei whose ground states decay exclusively through $\beta$ decay~\cite{Kondev_2021}. Among them, 1001 nuclei are of $ T_{1/2} \leq 10^6 \, \mathrm{s} $.
Considerable effort has been devoted to the theoretical description of $\beta$ decay,  including the Gross theory~\cite{Gross_theory, Tachibana_1990, Nakata_1997, Gross_theory_2}, the quasiparticle random-phase approximation (QRPA)~\cite{Engel_1999, Borzov_2000, M_ller_2003, Niu2013, Marketin_2016, pn_nuclear_properties}, and the nuclear shell model~\cite{Mart_nez_Pinedo_1999, Zhi_2013}.
The predictive power of these models is commonly assessed using the logarithmic root-mean-square (RMS) deviation,
\begin{equation} \label{eq:intro: rms_log10}
\sigma_{\rm rms}(\log_{10} T_{1/2}) =\sqrt{\frac{1}{N}\sum_{n=1}^{N} \bigg[\log_{10}\frac{T^{\rm exp}_{1/2, n}}{T^{\rm th}_{1/2, n}}\bigg]^2},
\end{equation}
where $T^{\rm exp}_{1/2}$ and $T^{\rm th}_{1/2}$ denote the experimental and theoretical half-lives, respectively.
Since this quantity is defined on a logarithmic scale, $\sigma_{\rm rms}=1$ corresponds to an RMS difference of one order of magnitude between the experimental and theoretical half-lives.
For nuclei with $T_{1/2}\leq100  \, \mathrm{s}$, the smallest reported logarithmic RMS deviations are approximately $0.53$ for the QRPA calculations~\cite{pn_nuclear_properties} and $0.40$ for the Gross theory~\cite{Gross_theory_2}. However, reliable $r$-process simulations generally require $\beta$-decay half-lives to be predicted within a factor of about two, corresponding to $\sigma_{\rm rms}\sim\log_{10}2\approx0.30$~\cite{Horowitz_2019}, indicating room for further improvement in existing theoretical models.

Following $\beta$ decay, the daughter nucleus may be populated in the excited states above the one-neutron separation energy $S_n$. These states can subsequently decay through neutron emission, giving rise to $\beta$-delayed neutron emission~\cite{pn_nuclear_properties}. The corresponding $\beta$-delayed neutron emission probability $P_n$ is defined as the probability that a $\beta$ decay is followed by the emission of one or more neutrons.
Despite their importance for $r$-process nucleosynthesis, the experimental data on $\beta$-delayed neutron emission remain limited. As of 2020, the measured one-, two-, and three-neutron emission probabilities ($P_{1n}$, $P_{2n}$, and $P_{3n}$) were available for only $312$, $33$, and $4$ nuclei, respectively~\cite{Birch_2015, Liang_2020}. In contrast to the larger database of $\beta$-decay half-lives, the scarcity of $P_n$ data makes theoretical predictions indispensable, and also challenging.

Theoretical descriptions of $P_n$ values generally combine a nuclear-structure model for $\beta$-decay with a separate treatment of neutron emission, which is often based on a statistical model.
For example, the FRDM12+(Q)RPA+HF~\cite{pn_nuclear_properties} and RHB+RQRPA~\cite{Marketin_2016} models achieve RMS deviations of approximately $17.4\%$ and $20.9\%$ for $P_{1n}$ predictions, respectively. 

On the one hand, neural networks have become an important tool in modern scientific research and have found widespread applications in nuclear physics~\cite{Pederson2022, Kulik2022, Boehnlein2022}.
Recent studies have demonstrated that neural-network approaches can substantially improve the predictive accuracy for a variety of nuclear properties, including nuclear masses~\cite{Niu2018, Utama2017, Yueksel2021, Niu2022, Yiu__2024, lu_2025, Lu_2026}, $\beta$-decay half-lives~\cite{Niu2019, Minato2022}, $\beta$-delayed neutron emission probabilities~\cite{Wu2021}, neutron-capture rates~\cite{Ma2019}, charge radii~\cite{Wu2020}, charge densities~\cite{shang_2022, yang_2023, shang_2024, wang_2026}, excitation spectra~\cite{Lasseri2020}, initial orientation of collision~\cite{yang_2024}, and fission yields~\cite{Lovell_2019, Wang_2019}.
For example, for the $\beta$-delayed neutron emission probabilities, recently a machine-learning approach reduced the RMS deviation to $9.8\%$~\cite{Wu2021}, demonstrating the potential of data-driven methods for improving $P_n$ predictions. However, this machine-learning study relied on a limited number of data points and did not explicitly incorporate underlying nuclear theories~\cite{Wu2021}. Developing a machine-learning framework that refines the key nuclear-structure inputs of established theoretical models therefore offers a promising route toward more accurate and physically grounded predictions of $\beta$-delayed neutron emission probabilities.

On the other hand, although $\beta$-decay rates and $\beta$-delayed neutron emission probabilities are intrinsically correlated, existing neural-network studies have treated them as independent observables~\cite{Wu2021}.
In contrast, conventional theoretical models calculate both quantities within a common framework, where $P_n$ values are directly determined by the $\beta$-strength distribution that also governs the $\beta$-decay rate~\cite{pn_theoretical_study}. Consequently, improvements in the description of $\beta$ decay should also have a significant impact on the predicted $\beta$-delayed neutron emission probabilities.

Another challenge arises from the limited amount of experimental $P_n$ data. While experimental $\beta$-decay information is available for $1113$ nuclei~\cite{Kondev_2021}, only $349$ nuclei have measured $\beta$-delayed neutron emission probabilities~\cite{Birch_2015,Liang_2020}. The scarcity of $P_n$ data hinders the training of purely data-driven models and limits their reliability when extrapolated to regions far from stability, such as nuclei with $58\leq Z\leq79$~\cite{Birch_2015, Liang_2020}.

Motivated by these considerations, in this study, we develop a unified neural-network framework in which the Gamow--Teller (GT) strength function serves as the common quantity underlying both $\beta$-decay rates and $\beta$-delayed neutron emission probabilities. This approach preserves their physical correlation, exploits the available experimental information more efficiently, and provides a consistent description of the two observables.
This paper is organized as follows.

The theoretical framework is presented in Sec.~\ref{Theoretical framework}, followed by the neural-network methodology in Sec.~\ref{Neural network}. The results and discussion are given in Sec.~\ref{Result for beta-decay rate and beta-delayed neutron emission probability}, followed by a summary and perspectives in Sec.~\ref{Conclusions and Perspectives}.

\section{Theoretical framework}

\label{Theoretical framework}

In this section, we outline the theoretical framework of Gross theory and the corresponding considerations and modifications in the present study. 

\subsection{General formalism of $\beta$ decay}

The Gross theory of $\beta$ decay~\cite{Gross_theory} describes decay rates in terms of averaged transition-strength distributions rather than individual nuclear states. By introducing single-particle strength functions for the Fermi and Gamow--Teller transitions, it provides a practical framework for systematic predictions of $\beta$-decay properties across a wide range of nuclei.

In general, the relation between decay rates $\lambda$ and half-lives $T_{1/2}$ reads
\begin{equation}
    \label{eq:halflife_rate_relation}
    T_{1/2} = \frac{\ln 2}{\lambda}.
\end{equation}
In particular, the $\beta$-decay rate can be written as~\cite{nutshell} 
\begin{align}
    \label{eq:fermi golden rule3.0}
    \lambda 
    &=\frac{m^5c^4}{2\pi^3\hbar^7}\sum_{\Omega} G_\Omega^2|\mathcal{M}_{\Omega}|^2f(Z_d,E_m),
\end{align}
where $G_\Omega$ and $|\mathcal{M}_\Omega|^2$ denote the coupling constants and the matrix elements for the transitions, while $\Omega$ represents different transition types in the decay process, which includes the Fermi and GT transitions in this study.
Moreover, $f(Z_d,E_m)$ is the Fermi integral 
\begin{align}
    \label{eq:fermi integral}
    f(Z_d,E_m)&=\frac{1}{m_e^5c^{10}}
    \int^{E_m}_{m_e} F(Z_d,E) E \nonumber \\
    & \qquad \times\sqrt{E^2-m_e^2c^4}(E_m-E)^2\, dE,
\end{align}
with $Z_d$ being the proton number of the daughter nucleus, $m_e$ being the electron mass and $E_m$ being the electron maximum energy~\cite{nutshell}. The Fermi function $F(Z_d,E)$ includes the Coulomb screening and relativistic nuclear finite-size corrections as~\cite{Gross_theory_2, KARPOV_2012}
\begin{equation}
    \label{eq:fermi2.0}
    F(Z_d,E) = 2(1+\gamma)(2p_eR)^{2(\gamma-1)}
    \bigg|\frac{\Gamma(\gamma+iy)}{\Gamma(2\gamma+1)}\bigg|^2
    e^{\pi y},
\end{equation}
where 
\begin{equation}
    \label{eq:gamma}
    \gamma = \sqrt{1-(\alpha Z_d)^2},
\end{equation}
\begin{equation}
    \label{eq:y}
    y=\frac{\alpha Z_d E}{p_e},
\end{equation}
and
\begin{equation}
    \label{eq:p_e}
    p_e = \sqrt{E_e^2-m_e^2}.
\end{equation}
Here, $R=r_0A^{1/3}$ is the nuclear radius, $r_0=1.2$~fm, $\Gamma$ is the gamma function, and $\alpha\approx1/137$ is the fine-structure constant.

For the Fermi transition, the spin angular momentum is $S=0$; while for the GT transition, the spin angular momentum is $S=1$~\cite{basic_concept}.
The corresponding coupling constants are denoted by $G_{\rm F}$ and $G_{\rm GT}$, respectively.
Equation~\eqref{eq:fermi golden rule3.0} can be written as
\begin{align}
    \label{eq:fermi golden rule4.0}
    \lambda &=\frac{m^5c^4}{2\pi^3\hbar^7}(G_{\rm F}^2|\mathcal{M}_{\rm F}|^2+G_{\rm GT}^2|\mathcal{M}_{\rm GT}|^2)f(Z_d,E_m),
\end{align}
where the ratio of these two coupling constants is approximately $G_{\rm GT}/G_{\rm F}\approx -1.259 \pm 0.004$~\cite{basic_concept}.

\subsection{Original Gross theory}
In the Gross theory~\cite{Gross_theory}, the transition matrix elements are written as an integral of the product of three functions, 
\begin{equation}
    \label{eq:M_if 3.0}
    |M_{\Omega}(E)|^2=
        \int^{\varepsilon_1}_{\varepsilon_0(E)}
        D_{\Omega}(E,\varepsilon)
        \frac{dn_1}{d\varepsilon}
        W(E,\varepsilon)\, d\varepsilon,
\end{equation}
where $\varepsilon_1$ is the maximum energy of the filled single-nucleon states, $\varepsilon_0(E)= \max \{\varepsilon_{\rm min},\, \varepsilon_1-Q-E\}$ with $\varepsilon_{\rm min}$ being the lowest single-particle energy of the parent nucleus as
\begin{equation}
    \label{eq:e_min}
    \varepsilon_{\rm min}
    =\varepsilon_1-\varepsilon_{\rm F}
    =\varepsilon_1-\frac{76.52}{(M^*_n/M_n)r_0^2}
    \left(\frac{n_1}{A}\right)^{2/3}~\rm{MeV},
\end{equation}
where $M^*_n$ is the effective nucleon mass with $M^*_n/M_n=0.6$, $\varepsilon_{\rm F}$ is the nucleon Fermi energy~\cite{Gross_theory}, and $n_1$ is the number of nucleons having a possibility of decay, so it is the neutron number $N$ for the $\beta^-$ decay in this study. 
The weight function $W(E,\varepsilon)\,d\varepsilon$ reflects the degree of vacancy of the final states as~\cite{Gross_theory}
\begin{equation}
    \label{eq:weight function}
    W(E,\varepsilon)=\begin{cases}
    1, & \text{if $\varepsilon + E\geq\varepsilon_1-Q$},\\
    0, & \text{if $\varepsilon + E<\varepsilon_1-Q$},
    \end{cases}
\end{equation}
with $Q$ as the $\beta$ decay $Q$ value.
Moreover, $dn_1/d\varepsilon$ is the single-particle energy distribution of the decaying nucleons as~\cite{Gross_theory_2}
\begin{equation}
    \label{eq:single-particle energy distribution}
    \frac{dn_1}{d\varepsilon}=
        \frac{2}{(2\pi\hbar)^3}
        4\pi V
        [2M^{*3}_n(\varepsilon-\varepsilon_{\rm min})]^{1/2},
\end{equation}
where $V$ is the appropriate nuclear volume. Therefore,
\begin{align}
    \label{eq: N}
    N&=n_1=\frac{8\pi V}{(2\pi\hbar)^3}
        \sqrt{2M_n^{*3}}
        \times \frac{2}{3} \varepsilon_{\rm F}^{3/2}.
\end{align}

Since the parent nucleus is assumed to be unpolarized, a factor $3$ is needed for the GT term because of $S=1$~\cite{Gross_theory}, i.e., $|\mathcal{M}_{\rm GT}(E)|^2=3|{M}_{\rm GT}(E)|^2$ while $|\mathcal{M}_{\rm F}(E)|^2=|{M}_{\rm F}(E)|^2$. 
In this study, the contribution of the Fermi transition is neglected because it is much smaller than that of the Gamow-Teller transition. The Fermi strength is concentrated in a narrow energy region, and most of it lies outside the energy window available for $\beta$ decay. In contrast, the Gamow-Teller strength is distributed over a wider energy range and contributes more effectively to the decay rate~\cite{Gross_theory}. Consequently, the contribution from $G^2_{\rm F} D_{\rm F}$ is neglected.
Therefore, when only allowed GT transition is considered, Eq.~\eqref{eq:fermi golden rule4.0} can be simplified as
\begin{align}
    \label{eq:fermi golden rule5.0}
    \lambda=&\, 
        \frac{m_e^5c^4}{2\pi^3\hbar^7}
        \int^0_{-Q}\sum_{\Omega=\rm F,\rm GT}
        G^2_{\Omega}|\mathcal{M}_{\Omega}(E)|^2
        f(Z_d,E_m)\, dE \nonumber \\
         \approx&\, \frac{m_e^5c^4}{2\pi^3\hbar^7}
        \int^0_{-Q}
        \int^{\varepsilon_1}_{\varepsilon_0(E)}
        3G^2_{\rm GT}D_{\rm GT}(E,\varepsilon) \nonumber \\
        &\qquad \times
        \frac{dn_1}{d\varepsilon}
        W(E,\varepsilon)
        f(Z_d,E_m)\, d\varepsilon\, dE.
\end{align}

In the Gross theory, the single-particle strength function $D_{\Omega}(E,\varepsilon)$ does not have an exact expression.
Four different forms were proposed in Ref.~\cite{Gross_theory} to approximate this function.
In this study, we use the form
\begin{equation}
    \label{eq:single-particle strength function}
    D_{\Omega}(E,\varepsilon)=\frac{1}{\sqrt{2\pi}\sigma_{\Omega}}e^{-(E-\Delta_{\Omega})^2/(2\sigma_{\Omega}^2)},
\end{equation}
which is independent of $\varepsilon$. Here, $\Delta_{\rm GT}$ and $\sigma_{\rm GT}$ are the resonance energy and the standard deviation.
Therefore, in Eq.~\eqref{eq:fermi golden rule5.0}, only $\frac{dn_1}{d\varepsilon} W(E,\varepsilon)$ depends on $\varepsilon$, and integrating over $\varepsilon$,
\begin{align}
    \label{eq:fermi golden rule6.0}
    \int^{\varepsilon_1}_{\varepsilon_0(E)}\frac{dn_1}{d\varepsilon} W(E,\varepsilon)\,d\varepsilon
    =N\bigg[1-\bigg(1-\frac{Q+E}{\varepsilon_{\rm F}}\bigg)^{3/2}\bigg].
\end{align}
Therefore, Eq.~\eqref{eq:fermi golden rule5.0} can be written as
\begin{align}
    \label{eq:fermi golden rule7.0}
    \lambda
        &=\frac{m_e^5c^4}{2\pi^3\hbar^7}
        \int^0_{-Q}
        3G^2_{\rm GT}D_{\rm GT}(E) \nonumber \\
        &\qquad \times N\left[1-\left(1-\frac{Q+E}{\varepsilon_F}\right)^{3/2}\right]
        f(-E)\, dE,
\end{align}
where we also denote $f(Z_d,E_m)=f(-E)$ with $-E=E_m-m_e$ when $Z_d$ is determined.

As discussed below, a neural-network representation of the single-particle GT strength function $D_{\rm GT}(E)$ is introduced to account for the missing physics associated with the above approximations, leading to improved predictions of both the $\beta$-decay rate and the $\beta$-delayed neutron emission probability in a consistent way.

\subsection{$\beta$-decay rate including even-odd mass difference}
\label{beta-decay rate}

The above formulation of the Gross theory does not explicitly account for pairing correlations and the associated even-odd mass staggering~\cite{Gross_theory}. Consequently, additional corrections are required for the even-even and odd-odd nuclei to incorporate the effects of energy gaps in the single-particle spectrum.

In the Gross theory, it is assumed that the single-nucleon states are pushed up and down by the pairing correlations with an energy gap of $2\Delta$ with~\cite{Gross_theory}
\begin{equation}
    \label{eq:Delta}
    \Delta=11.2/\sqrt{A}~{\rm MeV}.
\end{equation}
A more complete formulation of the $\beta$-decay rate, including the treatment of even-odd mass differences, was developed in Ref.~\cite{Gross_theory}. However, the resulting expressions are analytically involved and computationally demanding for the repeated evaluations required during the neural-network training.

In the present study, simplified expressions are therefore adopted to account for the even-odd mass differences while maintaining computational efficiency.
Explicitly, for the even-even nuclei, Eq.~\eqref{eq:fermi golden rule7.0} becomes
\begin{align}
    \label{eq:fermi golden rule_eveneven_new}
    \lambda
        &=\frac{m_e^5c^4}{2\pi^3\hbar^7}
        \int^0_{-Q-\Delta}
        3G^2_{\rm GT}D_{\rm GT}(E)
        f(-E) \nonumber \\
        &\qquad \times N\left[1-\left(1-\frac{Q+\Delta+E}{\varepsilon_F}\right)^{3/2}\right]
        dE.
\end{align}
For the even-odd and odd-even nuclei, there is no change in the single-nucleon states compared to the Fermi gas model; therefore, the decay rate remains the same as in Eq.~\eqref{eq:fermi golden rule7.0} in these cases.
For the odd-odd nuclei, Eq.~\eqref{eq:fermi golden rule7.0} becomes
\begin{align}
    \label{eq:fermi golden rule_oddodd_new}
    \lambda
        &=\frac{m_e^5c^4}{2\pi^3\hbar^7}
        \int^0_{-Q+\Delta}
        3G^2_{\rm GT}D_{\rm GT}(E)
        f(-E) \nonumber \\
        &\qquad\times N\left[1-\left(1-\frac{Q-\Delta+E}{\varepsilon_F}\right)^{3/2}\right]
        dE.
\end{align}
See Thesis~\cite{yiu__2025} for the detailed illustrations of the above equations.

To assess the impact of the above approximation, we compare the predictive performance of different versions of the Gross theory. The logarithmic RMS deviation of the $\beta$-decay rate is $0.770$ when the even-odd mass differences are neglected. By explicitly including these effects, the complete formulation in Ref.~\cite{Gross_theory} reduces the deviation to $0.538$, while the simplified formulation adopted in the present study yields a deviation of $0.567$. Although the simplified treatment is slightly less accurate than the complete one, the difference is relatively small and will be largely compensated by the subsequent neural-network refinement of the GT strength functions.

\begin{widetext}
\subsection{$\beta$-delayed neutron emission probability}
\label{beta delayed neutron emission probability}

The $\beta$-delayed neutron emission probability can be calculated in a similar manner~\cite{pn_theoretical_study,pn_nuclear_properties}.
Following $\beta$ decay, the daughter nucleus may be populated in the excited states above the neutron separation energy $S_n$. These states can subsequently decay through neutron emission, giving rise to $\beta$-delayed neutron emission~\cite{pn_nuclear_properties}. 
Within the framework of Gross theory, the $\beta$-delayed neutron emission probability $P_n$ is given by the ratio of the partial $\beta$-decay rate feeding states above the neutron separation energy to the total $\beta$-decay rate~\cite{pn_theoretical_study},
\begin{align}
    \label{eq: pn1}
    P_n &= \frac
    {\int^0_{-Q+S_n}
        3G^2_{\rm GT}D_{\rm GT}(E)
        N[1-(1-\frac{Q+E}{\varepsilon_F})^{3/2}]
        f(-E) dE}
    {\int^0_{-Q}
        3G^2_{\rm GT}D_{\rm GT}(E)
        N[1-(1-\frac{Q+E}{\varepsilon_F})^{3/2}]
        f(-E) dE} \nonumber \\
    &= \frac{1}{\lambda}
    \frac{m_e^5c^4}{2\pi^3\hbar^7}
        \int^0_{-Q+S_n}
        3G^2_{\rm GT}D_{\rm GT}(E)
        N\left[1-\left(1-\frac{Q+E}{\varepsilon_F}\right)^{3/2}\right]
        f(-E)\, dE \equiv \frac{\lambda_{sn}}{\lambda}.
\end{align}

When the even-odd mass differences are taken into account in the $\beta$-delayed neutron emission, Eq.~\eqref{eq: pn1} is modified similarly to Eqs.~\eqref{eq:fermi golden rule_eveneven_new} and \eqref{eq:fermi golden rule_oddodd_new}.
For the even-even nuclei, Eq.~\eqref{eq: pn1} will be modified into
\begin{equation}
    \label{eq: pn1 eveneven}
    P_n = \frac{
    \begin{aligned}
        \int^0_{-Q-\Delta+S_n}
        3G^2_{\rm GT}D_{\rm GT}(E)
        N
        \left[1-\left(1-\frac{Q+\Delta+E}{\varepsilon_F}\right)^{3/2}\right]f(-E)\, dE
    \end{aligned}
    }{
    \begin{aligned}
        \int^0_{-Q-\Delta}
        3G^2_{\rm GT}D_{\rm GT}(E)
        N
        \left[1-\left(1-\frac{Q+\Delta+E}{\varepsilon_F}\right)^{3/2}\right]f(-E)\, dE
    \end{aligned}
    }.
\end{equation}
For the odd-odd nuclei, Eq.~\eqref{eq: pn1} becomes
\begin{equation}
    \label{eq: pn1 oddodd}
    P_n = \frac{
    \begin{aligned}
        \int^0_{-Q+\Delta+S_n}
        3G^2_{\rm GT}D_{\rm GT}(E)
        N
        \left[1-\left(1-\frac{Q-\Delta+E}{\varepsilon_F}\right)^{3/2}\right]f(-E)\, dE
    \end{aligned}
    }{
    \begin{aligned}
        \int^0_{-Q+\Delta}
        3G^2_{\rm GT}D_{\rm GT}(E)N
        \left[1-\left(1-\frac{Q-\Delta+E}{\varepsilon_F}\right)^{3/2}\right]f(-E)\, dE
    \end{aligned}}.
\end{equation}
No changes for the even-odd and odd-even nuclei.

\section{Design of neural network}

\label{Neural network}

A deep neural network (DNN)~\cite{Sombillo_2020} consisting of multiple hidden layers is employed in the present study.
Compared with shallow neural networks, DNNs are capable of representing complex nonlinear relationships more efficiently and often achieve comparable accuracy with fewer parameters~\cite{Mhaskar_2017}.

In the present study, the DNN is trained to predict the single-particle Gamow-Teller strength functions $D_{\rm GT}(E)$, from which both the $\beta$-decay rates and the $\beta$-delayed neutron emission probabilities are subsequently calculated within the Gross theory.

For this purpose, we rewrite Eq.~\eqref{eq:fermi golden rule7.0} as
\begin{align}
    \label{eq: neural network: fermi golden rule}
    \lambda 
    =\int^0_{-Q}
        D_{\rm GT}(E)
        G(E)\, dE,
\end{align}
where
\begin{equation}
    \label{eq: neural network: G(E)}
    G(E)
    =\frac{m_e^5c^4}{2\pi^3\hbar^7}
        3G^2_{\rm GT}
        N\left[1-\left(1-\frac{Q+E}{\varepsilon_F}\right)^{3/2}\right]
        f(-E)
\end{equation}
contains all the analytical parts independent of $D_{\rm GT}(E)$. 
For even-even  nuclei, Eq.~\eqref{eq: neural network: G(E)} becomes
\begin{equation}
    \label{eq: neural network: G(E) eveneven}
    G(E)
    =\frac{m_e^5c^4}{2\pi^3\hbar^7}
        3G^2_{\rm GT}
        N\left[1-\left(1-\frac{Q+\Delta+E}{\varepsilon_F}\right)^{3/2}\right]
        f(-E),
\end{equation}
while for odd-odd nuclei, it becomes
\begin{equation}
    \label{eq: neural network: G(E) oddodd}
    G(E)
    =\frac{m_e^5c^4}{2\pi^3\hbar^7}
        3G^2_{\rm GT}
        N\left[1-\left(1-\frac{Q-\Delta+E}{\varepsilon_F}\right)^{3/2}\right]
        f(-E).
\end{equation}
\end{widetext}

In practical calculations, the midpoint Riemann sum method~\cite{Riemann_Sums1} is applied to calculate the integral of $E$ over $-Q$ to $0$, i.e.,
\begin{align}
    \label{eq: neural network: fermi golden rule2.0}
    \lambda 
    &=\int^0_{-Q}
        D_{\rm GT}(E)
        G(E) dE \nonumber \\
    &\approx \sum_{E_{\rm m.p.}}
        D_{\rm GT}(E_{\rm m.p.})
        G(E_{\rm m.p.}) \Delta E.
\end{align}
The region between $-Q$ and $0$ is divided equally into $200$ intervals, 
\begin{equation}
    \label{eq: neural network: intervals}
    \Delta E=\frac{0-(-Q)}{200}=\frac{Q}{200},
\end{equation}
and thus the midpoints read
\begin{equation}
    \label{eq: neural network: E-midpoint}
    E_{\rm m.p.}=
    -\frac{\Delta E}{2}, -\frac{3\Delta E}{2}, \cdots, -Q+\frac{\Delta E}{2}.
\end{equation}
Similarly, the numerator $\lambda_{sn}$ of $P_n$ in Eq.~\eqref{eq: pn1} is also calculated by the Riemann sum
\begin{align}
    \label{eq: neural network: pn numerator fermi golden rule2.0}
    \lambda_{sn} 
    &=\int^0_{-Q+S_{n}}
        D_{\rm GT}(E)
        G(E) dE \nonumber \\
    &\approx \sum_{E_{\rm m.p.}}
        D_{\rm GT}(E_{\rm m.p.})
        G(E_{\rm m.p.}) \Delta E,
\end{align}
with $200$ equal intervals
\begin{equation}
    \label{eq: neural network: pn: intervals}
    \Delta E=\frac{0-(-Q+S_{n})}{200}=\frac{Q-S_{n}}{200}.
\end{equation}
The midpoints used are
\begin{equation}
    \label{eq: neural network: pn: E-midpoint}
    E_{\rm m.p.}=
    -\frac{\Delta E}{2}, -\frac{3\Delta E}{2}, \cdots, -Q+S_{n}+\frac{\Delta E}{2}.
\end{equation}
Note that the corresponding modifications on the choice of $E_{\rm m.p.}$ are carried out according to Eqs.~\eqref{eq:fermi golden rule_eveneven_new}, \eqref{eq:fermi golden rule_oddodd_new}, \eqref{eq: pn1 eveneven}, and \eqref{eq: pn1 oddodd} for the even-even and odd-odd nuclei~\cite{yiu__2025}.

\begin{figure}
    \includegraphics[width=\linewidth]{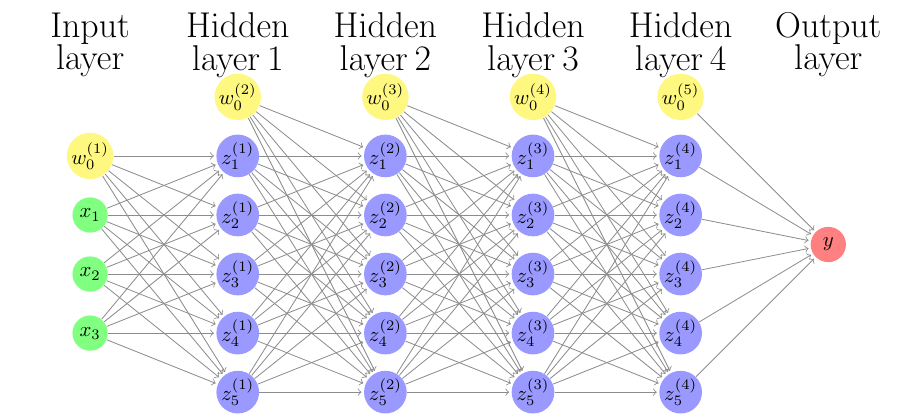}
    \caption{Deep neural network (DNN) consisting of an input layer, four hidden layers, and an output layer. 
    For each of the input and hidden layers, there is a bias term shown with a yellow circle.}
    \label{fig:neural network:Gross neural network}
\end{figure}

As shown in Fig.~\ref{fig:neural network:Gross neural network}, DNNs, consisting of an input layer, four hidden layers, and an output layer, are used for modeling $D_{\rm GT}$ in the present study.
The relations between input, hidden, and output layers are given by
\begin{align}
    \label{eq:beta DNN.1}
    z^{(1)}_j&=S(\sum_i w^{(1)}_{ji}x_i+w^{(1)}_{j0}), \\
    \label{eq:beta DNN.2}
    z^{(2)}_k&=S(\sum_j w^{(2)}_{kj}z^{(1)}_j+w^{(2)}_{k0}), \\
    \label{eq:beta DNN.3}
    z^{(3)}_l&=S(\sum_k w^{(3)}_{lk}z^{(2)}_k+w^{(3)}_{l0}), \\
    \label{eq:beta DNN.4}
    z^{(4)}_m&=S(\sum_l w^{(4)}_{ml}z^{(3)}_l+w^{(4)}_{m0}), \\
    \label{eq:beta DNN.5}
    y&=\exp(\sum_m w^{(5)}_{m}z^{(4)}_m+w^{(5)}_{0}),
\end{align} 
where $x_i$, $z^{(1)}_j$, $z^{(2)}_k$, $z^{(3)}_l$, $z^{(4)}_m$, and $y$ are the inputs, the hidden units from the first to the fourth hidden layers, and the output, respectively. 
Here, $\boldsymbol{w}=\{w^{(1)}_{ji},w^{(2)}_{kj},w^{(3)}_{lk},w^{(4)}_{ml},w^{(5)}_{m},w^{(1)}_{j0},w^{(2)}_{k0}, w^{(3)}_{l0}, w^{(4)}_{m0},w^{(5)}_{0}\}$ are the parameters for training, 
and $S$ is the sigmoid function~\cite{TensorFlow:activations} 
\begin{equation}
    \label{eq:sigmoid}
    S(x)=\frac{1}{1+e^{-x}}.
\end{equation}
Since, in the Gross theory, the function $D_{\rm GT}(E)G(E)$ is always positive within the upper and lower limits of the integral, the output layer should always be positive during training. Therefore, the exponential function $\exp$ is used in the output layer to ensure the output $y$ of the neural network is positive. 

For the four hidden layers, each of them consists of $5$ hidden units and a bias, so there are in total $116$ parameters in $\boldsymbol{w}$ in the present DNN.
For these $116$ parameters, their initial values are obtained by two different initializers. 
The parameters $\{w^{(1)}_{ji},w^{(2)}_{kj},w^{(3)}_{lk},w^{(4)}_{ml},w^{(5)}_{m}\}$ are initialized by the Glorot uniform initializer~\cite{TensorFlow:initializers}, which initializes the parameters from a uniform distribution within $[- {\rm limit}, {\rm limit}]$, with ${\rm limit} = \sqrt{6/(f_{\rm in}+f_{\rm out})}$. Here, $f_{\rm in}$ and $f_{\rm out}$ denote the numbers of input and output units of that layer, respectively. 
The parameters $\{w^{(1)}_{j0},w^{(2)}_{k0}, w^{(3)}_{l0}, w^{(4)}_{m0},w^{(5)}_{0}\}$ are initialized by the Zeros initializer~\cite{TensorFlow:initializers}, which sets the parameters to zero initially.

The input layer is $\boldsymbol{x}=\{Z, N, E\}$, including the proton number $Z$ of parent nuclei, the neutron number $N$ of parent nuclei, and the energy difference $E$ between the final and initial states of the $\beta$-decay.  
Since the midpoint Riemann sum is used in this study to calculate the integral, the midpoints $E_{\rm m.p.}$ are used as the input $E$.
The output $y$ represents the single-particle strength function $D_{\rm GT}(E; Z, N)$.

In this study, the training of the neural network for the $\beta$ decay is separated into two parts: the pre-training using the Gross theory formula, and the training using the experimental data, as explained in detail in Subsections~\ref{Pre-training using the theoretical formula} and ~\ref{Training with experimental data}, respectively.

\subsection{Pre-training with Gross theory}
\label{Pre-training using the theoretical formula}

In the pre-training, the DNN is trained using the analytical expression~\eqref{eq:single-particle strength function} with the values of $\sigma_{\rm GT}$ and $\Delta_{\rm GT}$ given in Refs.~\cite{Gross_theory_2, Jiyu2023}.

In such a pre-training, 3507 nuclei with $20\leq Z \leq 82$ and $25\leq N \leq 200$ are used. 
For each of the nuclei, $200$ $E_{\rm m.p.}$ are generated using Eq.~\eqref{eq: neural network: E-midpoint}, and the corresponding $D_{\rm GT}(E_{\rm m.p.})$ are generated by Eq.~\eqref{eq:single-particle strength function}. 
For the $Q$ values used to generate the $E_{\rm m.p.}$, the Weizs\"acker-Skyrme (WS4) formula~\cite{Wang2014} is used, so the result generated can be used to compare with the existing Gross theory~\cite{Gross_theory_2}, which also uses WS4 to predict the $Q$ value.
Therefore, there are in total $701400$ sets of data generated, where $80\%$ of them are randomly selected to be the training set, and the remaining $20\%$ of them are the validation set. 

The mean-square error is used as the loss function~\cite{TensorFlow:losses},
\begin{equation}
    \label{eq:neural network: mse}
    {\rm mse}(\boldsymbol{w})
    =\frac{1}{M}\sum_{\boldsymbol{x}} (D_{\rm GT}(\boldsymbol{x})-y(\boldsymbol{x}))^2,
\end{equation}
with $\boldsymbol{x}=\{Z,N,E\}$, $D_{\rm GT}(\boldsymbol{x})$ from Eq.~\eqref{eq:single-particle strength function}, $y(\boldsymbol{x})$ from Eq.~\eqref{eq:beta DNN.5}, and $M$ being the number of data in the training and validation sets.
The Adam algorithm~\cite{Kingma2015} with a learning rate of $0.01$ is used during the training. A total of $500$ epochs are run for the training, and the resulting DNN is saved for the next training using the experimental data.

In the pre-training, $5$ different seed numbers are used, which affect the initial values of the parameters in $\boldsymbol{w}$. Trying different seed numbers can help us prepare more DNNs, which are used in the next training to find the one with the best prediction power.

\subsection{Training with experimental data}
\label{Training with experimental data}

After the pre-training in Subsection~\ref{Pre-training using the theoretical formula}, the DNNs are further trained using the experimental data.
Since $D_{\rm GT}(E)$ can be used for both the $\beta$ decays and the $\beta$-delayed neutron emissions, both types of experimental data can be used consistently in the present training.

The aim of this work is to predict $\beta$-decay properties for nuclei without experimental data. Since experimental nuclear masses are also unavailable for many nuclei, they are not used to calculate the $\beta$-decay $Q$ values or neutron separation energies $S_n$. Instead, these quantities are calculated consistently from theoretical mass models. For the subsequent training, two mass models are considered. One is the WS4 model~\cite{Wang2014}, and the other is the FRDM12+DNN model, a DNN-based nuclear-mass model developed in a previous study~\cite{Yiu__2024}.

The experimental data of the $\beta$-decay rate are taken from NUBASE2020~\cite{Kondev_2021}, and the experimental data of the $\beta$-delayed neutron emission probability are taken from two databases~\cite{Birch_2015, Liang_2020}. 
Only the experimental data with $20\leq Z \leq 82$, $25\leq N \leq 200$, $\beta$-decay half-life $T_{1/2}<10^6 \, \mathrm{s}$, and a positive $Q$ value in the mass model used are used for the $\beta$-decay rate. For the experimental data of the $\beta$-delayed neutron emission probability, one more criterion, i.e., $S_{n}>0$, is needed. 
The criteria of $Q$ values and $S_n$ are determined by the WS4 or FRDM12+DNN models. As a result, the former selects $797$ data for the $\beta$-decay rate $\lambda$ and $209$ data for the $\beta$-delayed neutron emission probability $P_{n}$; the latter selects $799$ data for $\lambda$ and $209$ data for $P_{n}$.
In the training, $80\%$ of the data are randomly selected to be the training set, and the remaining $20\%$ of the data are the validation set. Therefore, the training set for the DNN model based on FRDM12+DNN model is different from that for the DNN model based on WS4 model.

For the $\beta$-decay rate, the rate $\lambda$ is used to compare the experimental data and neural network predictions. For the $\beta$-delayed neutron emission probability, to reduce the complexity of the function, only the numerator $\lambda_{sn}$ of $P_n$ in Eq.~\eqref{eq: pn1} is used to compare the experimental data and neural network predictions. Therefore, for the $\beta$-delayed neutron emission probability, the experimental $\lambda_{sn}$ is deduced by 
\begin{equation}
    \label{eq: pn numerator 2}
    \lambda_{sn} = P_n \times \lambda.
\end{equation}

In the neural network, the mean-square error of the logarithmic function is used as the loss function~\cite{TensorFlow:losses}
\begin{equation}
    \label{eq:neural network: mse_log10}
    {\rm mse}\log_{10}(\boldsymbol{w})
    =\frac{1}{M}\sum_{Z,N} (\Delta\log(Z,N,\boldsymbol{w}))^2,
\end{equation}
with
\begin{align}
    \label{eq: neural network: log_diff1}
    \Delta\log (Z, N,\boldsymbol{w}) =
    &\log_{10}(\lambda)\nonumber \\
    &-\log_{10}\bigg(\sum\limits_{E=-Q}^{E=0}
        y(\boldsymbol{x})G(E) \Delta E\bigg)
\end{align}
for $\beta$ decay, and 
\begin{align}
    \label{eq: neural network: log_diff2}
    \Delta\log(Z,N,\boldsymbol{w})=
    &\log_{10}(\lambda_{sn})\nonumber \\
    &-\log_{10}\bigg(\sum\limits_{E=-Q+S_{n}}^{E=0}
        y(\boldsymbol{x})G(E) \Delta E\bigg)
\end{align}
for $\beta$-delayed neutron emission.
Here, $M$ is the number of nuclei in the training and validation sets,  $y(\boldsymbol{x})$ is the output from the neural network in Eq.~\eqref{eq:beta DNN.5} with the corresponding input set $\boldsymbol{x}=\{Z,N,E\}$.

The logarithmic mean-square error, ${\rm mse}\log_{10}(\boldsymbol{w})$, is adopted as the loss function instead of the conventional mean-square error, ${\rm mse}(\boldsymbol{w})$, because the experimental $\beta$-decay rates span more than eight orders of magnitude, ranging from approximately $10^{-6}$ to $10^{2} \, \mathrm{s}^{-1}$. If the standard mean-square error is used, nuclei with large decay rates contribute disproportionately to the loss function, whereas the influence of nuclei with small decay rates becomes negligible. This will lead to poorer predictive performance for the long-lived nuclei.

The Adam optimizer~\cite{Kingma2015} with a learning rate of $10^{-4}$ is employed for network training. A total of $25000$ training epochs are performed, and the model corresponding to the minimum validation loss, ${\rm mse}\log_{10}(\boldsymbol{w})$, is selected for subsequent analysis.
To assess the robustness of the training procedure, five different random seeds (${\rm seed}=1$--$5$) are considered for both WS4 and FRDM12+DNN, resulting in a total of ten trained DNNs.

Once trained, the DNNs provide a prediction for the single-particle Gamow-Teller strength function $D_{\rm GT}$. This predicted strength function is subsequently incorporated into the Gross theory to calculate the $\beta$-decay rate $\lambda$ and the neutron-emission decay rate $\lambda_{sn}$ through Eqs.~\eqref{eq: neural network: fermi golden rule2.0} and~\eqref{eq: neural network: pn numerator fermi golden rule2.0}, respectively. The $\beta$-delayed neutron emission probability $P_n$ is then obtained from Eq.~\eqref{eq: pn1}.

\section{Results and discussion}
\label{Result for beta-decay rate and beta-delayed neutron emission probability}

The overall performance of DNNs with different choices of model configurations is discussed in Sec.~\ref{Overall performance for all models with different hyperparameters}. The predictive capabilities for $\beta$-decay rates and $\beta$-delayed neutron emission probabilities are analyzed in detail in Secs.~\ref{section: beta decay rate} and~\ref{section: beta delayed neutron emission probability}, respectively. In addition, the evolution of the predicted single-particle Gamow--Teller strength function $D_{\rm GT}$ during pretraining and training is examined in Sec.~\ref{section: Evolution of the function}, providing an insight into how the neural network refines the nuclear-structure input to the Gross theory.

\subsection{Overall performance with different model configurations}
\label{Overall performance for all models with different hyperparameters}

\begin{figure*}
    \centering
    \includegraphics[width=\linewidth]{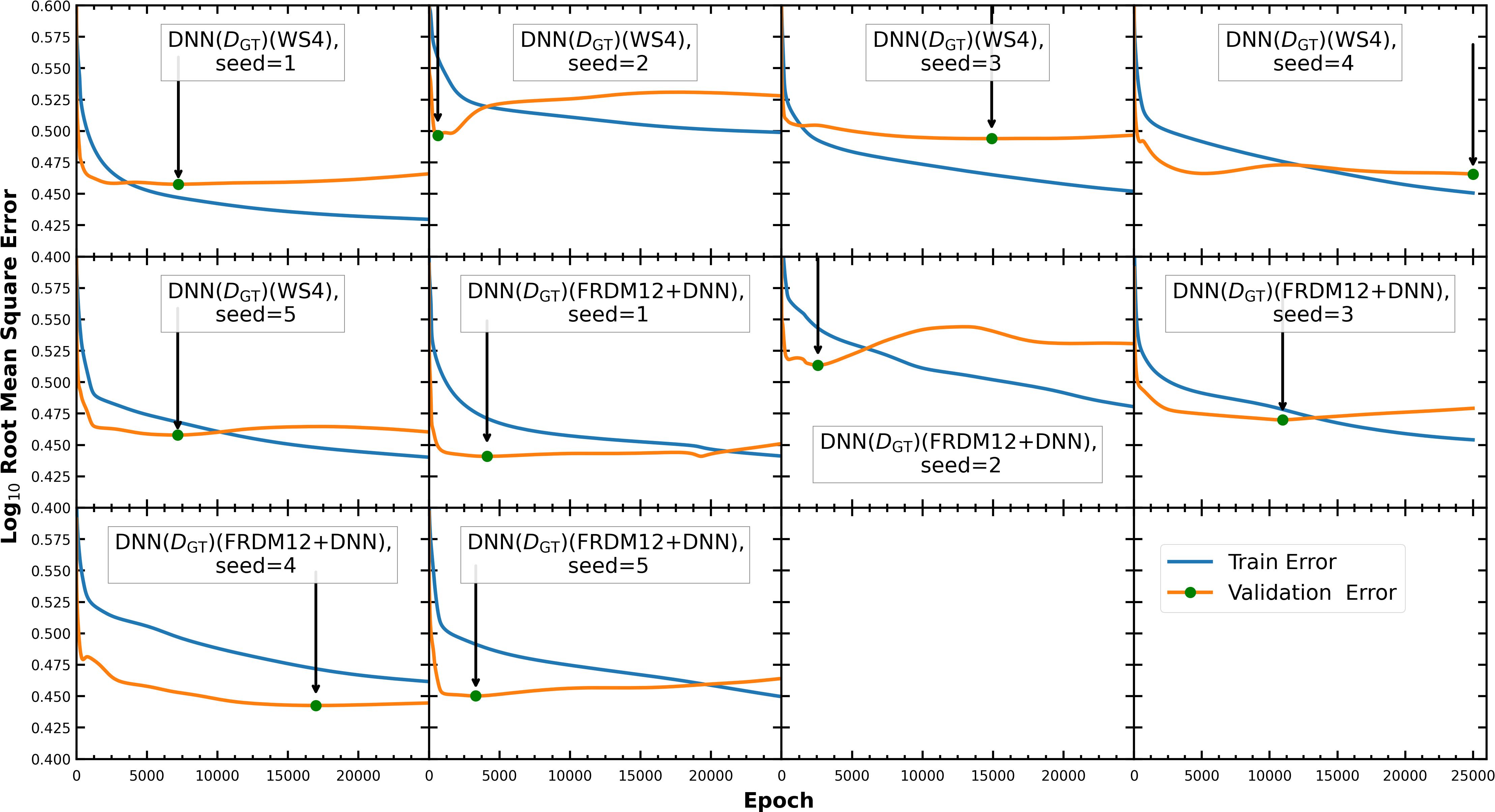}
    \caption{The $\log_{10}$ RMS deviations for the training and validation sets as functions of training epoch. Results are shown for the DNNs based on the WS4 and FRDM12+DNN mass models with five random seeds, ${\rm seed}=1$--$5$. The blue and orange curves denote the deviations of the training and validation sets, respectively. The arrow indicates the minimum validation deviation achieved within $25000$ training epochs.}
    \label{fig: beta decay: epoch}
\end{figure*}

\begin{table*}
    \begin{center}
    \caption{The $\rm log_{10}$ RMS deviations of $\beta$-decay rate and $\beta$-delayed neutron emission probability between the experimental data~\cite{Kondev_2021, Birch_2015, Liang_2020}  and the model predictions. 
    For comparison, the corresponding deviations between the experimental data and the Gross theory calculated in Sec.~\ref{beta-decay rate} and~\ref{beta delayed neutron emission probability} are shown in the last row. 
    For each seed number, the $\rm log_{10}$ RMS deviations for the training and validation sets are denoted by $\sigma_{\rm train}$ and $\sigma_{\rm valid}$, respectively.
    The third column shows the $\rm log_{10}$ RMS deviations for $\beta$-decay rate, denoted by $\sigma_{\lambda}$. 
    The last two columns show the $\rm log_{10}$ RMS deviations for $\beta$-delayed neutron emission probabilities, where $\sigma_{P_n}$ is evaluated using model-predicted $\beta$-decay rates in the denominator, while $\sigma'_{P_n}$ is evaluated using the experimental $\beta$-decay rates from the NUBASE2020 database~\cite{Kondev_2021}.
    The models with the smallest deviations for the validation set are highlighted in gray.}
        \begin{tabular}{c c c c c c} 
         \hline
         Model configurations & $\sigma_{\rm train}$ & $\sigma_{\rm valid}$ & $\sigma_{\lambda} $ & $\sigma_{P_{n}}$ & $\sigma'_{P_n}$\\ [0.5ex] 
         \hline\hline
         WS4, seed $=1$ 
         & $0.4470$ & \cellcolor[HTML]{C0C0C0}$0.4576$ & $0.4382$ & $0.5544$ & $0.4857$ \\ 
         WS4, seed $=2$  
         & $0.5584$ & $0.4964$ & $0.5458$ & $0.6602$ & $0.5472$ \\
         WS4, seed $=3$
         & $0.4652$ & $0.4939$ & $0.4664$ & $0.5812$ & $0.4838$ \\ 
         WS4, seed $=4$ 
         & $0.4506$ & $0.4657$ & $0.4507$ & $0.5550$ & $0.4617$ \\
         WS4, seed $=5$
         & $0.4682$ & $0.4579$ & $0.4546$ & $0.6093$ & $0.5031$ \\
         \hline
         FRDM12+DNN, seed $=1$ 
         & $0.4712$ & \cellcolor[HTML]{C0C0C0}$0.4409$ & $0.4495$ & $0.5742$ & $0.5074$ \\
         FRDM12+DNN, seed $=2$ 
         & $0.5430$ & $0.5135$ & $0.5334$ & $0.6050$ & $0.5322$ \\
         FRDM12+DNN, seed $=3$ 
         & $0.4783$ & $0.4700$ & $0.4645$ & $0.5764$ & $0.4934$ \\
         FRDM12+DNN, seed $=4$ 
         & $0.4718$ & $0.4426$ & $0.4567$ & $0.5783$ & $0.4781$ \\
         FRDM12+DNN, seed $=5$ 
         & $0.4913$ & $0.4502$ & $0.4685$ & $0.6154$ & $0.5114$ \\
         \hline 
         Gross theory 
         & $0.6522$ & $0.6206$ & $0.6608$ & $0.6877$ & $0.5804$ \\
         \hline
        \end{tabular}
    \label{table: beta decay: rms}
    \end{center}
\end{table*}

The neural networks using WS4 as the mass model to calculate $Q$ value and $S_{n}$ are denoted by DNN$(D_{\rm GT})(\rm WS4)$ with ${\rm seed=1}$--$5$, while those using FRDM12+DNN as the mass model to calculate $Q$ value and $S_{n}$ are denoted by DNN$(D_{\rm GT})(\rm FRDM12+DNN)$ with ${\rm seed}=1$--$5$.
Figure~\ref{fig: beta decay: epoch} shows the evolution of the logarithmic RMS deviations defined in Eq.~\eqref{eq:intro: rms_log10} during training. For some models, such as DNN$(D_{\rm GT})(\rm WS4)$ with ${\rm seed}=1,3$ and DNN$(D_{\rm GT})(\rm FRDM12+DNN)$ with ${\rm seed}=4$, the logarithmic RMS deviations of the validation sets change only slightly after 10,000 epochs, indicating that overfitting is not significant. 
However, for some other models, such as DNN$(D_{\rm GT})(\rm WS4)$ with ${\rm seed}=2$ and DNN$(D_{\rm GT})(\rm FRDM12+DNN)$ with ${\rm seed}=2$, the logarithmic RMS deviations of the validation sets increase rapidly after reaching their minimum values, indicating substantial overfitting. 
Therefore, for each set of model configurations, only the epoch corresponding to the minimum logarithmic RMS deviation of the validation set is selected, as indicated by the arrows in Fig.~\ref{fig: beta decay: epoch}. The corresponding results are summarized in Table~\ref{table: beta decay: rms}.
In addition, to assess the predictive power for the $\beta$-decay rate and the $\beta$-delayed neutron emission probability separately, the logarithmic RMS deviations for $\lambda$ and $P_n$ are also calculated and presented in the third and fourth columns of Table~\ref{table: beta decay: rms}.

As shown in Table~\ref{table: beta decay: rms}, seven of the ten model configuration sets yield logarithmic RMS deviations below $\log_{10}3 \approx 0.477$ on the validation set, corresponding to an RMS prediction-to-experiment ratio of less than three. Among the five random seeds considered, the models with ${\rm seed}=1$ achieve the smallest logarithmic RMS deviations for both DNN$(D_{\rm GT})(\mathrm{WS4})$ and DNN$(D_{\rm GT})(\mathrm{FRDM12+DNN})$. Consequently, only these two models will be used for the following analysis.

Moreover, it is interesting to note that the logarithmic RMS deviations of the predicted $\beta$-delayed neutron emission probabilities are approximately $0.10$--$0.17$ larger than those of the predicted $\beta$-decay rates. This difference arises because, in the calculation of $\sigma_{P_n}$ reported in Table~\ref{table: beta decay: rms}, both the numerator and denominator of $P_n$ are predicted by the trained model. During training, however, only the numerator, $\lambda_{sn}$ in Eq.~\eqref{eq: pn numerator 2}, is constrained using the experimental values of $P_n$ and $\lambda$. Consequently, using the trained model to predict the denominator introduces an additional source of error, resulting in larger deviations in the predicted $P_n$ values.

As shown in the last two columns of Table~\ref{table: beta decay: rms}, using the experimental $\beta$-decay rates from NUBASE2020~\cite{Kondev_2021} as the denominator of $P_n$ reduces the logarithmic RMS deviation of the predicted $\beta$-delayed neutron emission probabilities by approximately $0.07$--$0.12$ relative to the results obtained using model-predicted denominators. This reduction is expected because $\lambda_{sn}$ is constructed during training from the experimental values of both $P_n$ and $\lambda$, consistent with the procedure used to calculate $\sigma'_{P_n}$. However, experimental $\beta$-decay rates are unavailable for most nuclei. Therefore, to construct a consistent table of predicted $\beta$-delayed neutron emission probabilities for all nuclei that can undergo this process, both the numerator and denominator of $P_n$ must be calculated using the trained neural network.

\subsection{$\beta$-decay rate}
\label{section: beta decay rate}
\begin{figure}
    \centering
    \includegraphics[width=\linewidth]{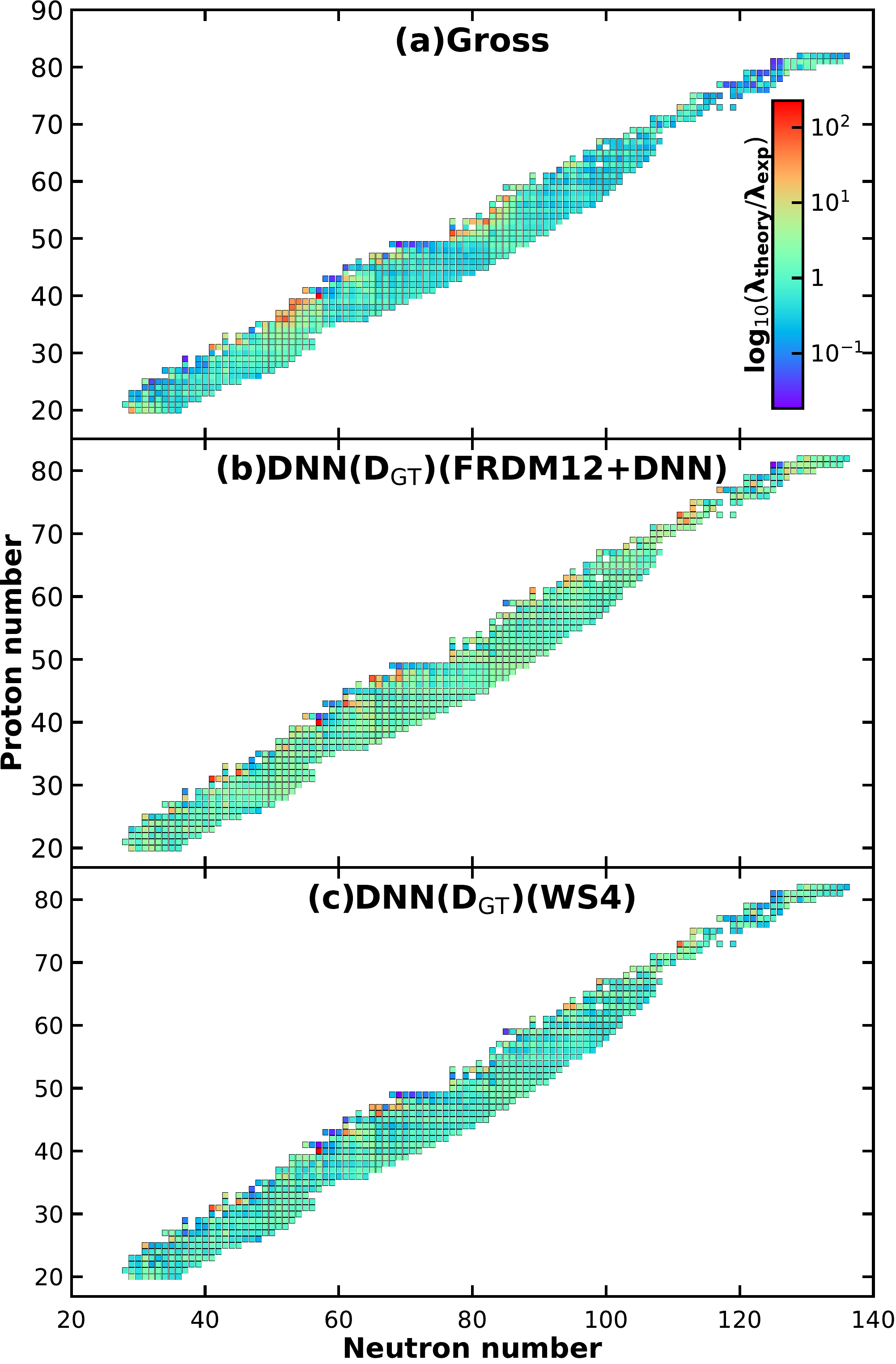}
    \caption{Differences of $\log_{10}(\lambda)$ between experimental data and theoretical predictions for (a) Gross theory, (b) DNN$(D_{\rm GT})(\rm FRDM12+DNN)$, and (c) DNN$(D_{\rm GT})(\rm WS4)$.}
    \label{fig:beta decay:decay rate.pdf}
\end{figure}
Figure~\ref{fig:beta decay:decay rate.pdf}(a) shows the logarithmic differences between the experimental $\beta$-decay rates $\lambda$ and the corresponding predictions of the Gross theory. Panels (b) and (c) show the corresponding differences for the DNN$(D_{\rm GT})(\mathrm{FRDM12+DNN})$ and DNN$(D_{\rm GT})(\mathrm{WS4})$ models, respectively. For both neural-network models, more than half of the nuclei exhibit logarithmic differences within the range $-0.25$ to $0.25$. In contrast, only approximately one quarter of the nuclei predicted by the original Gross theory fall within this range. These results demonstrate that the neural-network approach substantially improves the accuracy of the Gross-theory predictions for $\beta$-decay rates.

However, for all the Gross theory, DNN$(D_{\rm GT})(\mathrm{FRDM12+DNN})$ and DNN$(D_{\rm GT})(\mathrm{WS4})$ models, the predictions on the neutron-deficient region are poorer than those for the neutron-rich region. As the nuclei approach the stability line, the smaller $Q$ values confine the $\beta$ decay within a narrow energy window. The $\beta$-decay rates then become sensitive to the strength and energies of individual low-lying states. Since the Gross theory replaces discrete transitions with an averaged strength distribution~\cite{Gross_theory}, it may not fully reproduce these detailed low-energy structures. Experimental studies of neutron-deficient nuclei have shown that the $\beta$ strength can be fragmented among many low-lying states, in contrast to the smooth strength distribution assumed in the Gross theory~\cite{Firestone_2015}. This effect may contribute to the larger deviations for longer-lived nuclei.

\begin{figure}
    \centering
    \includegraphics[width=\linewidth]{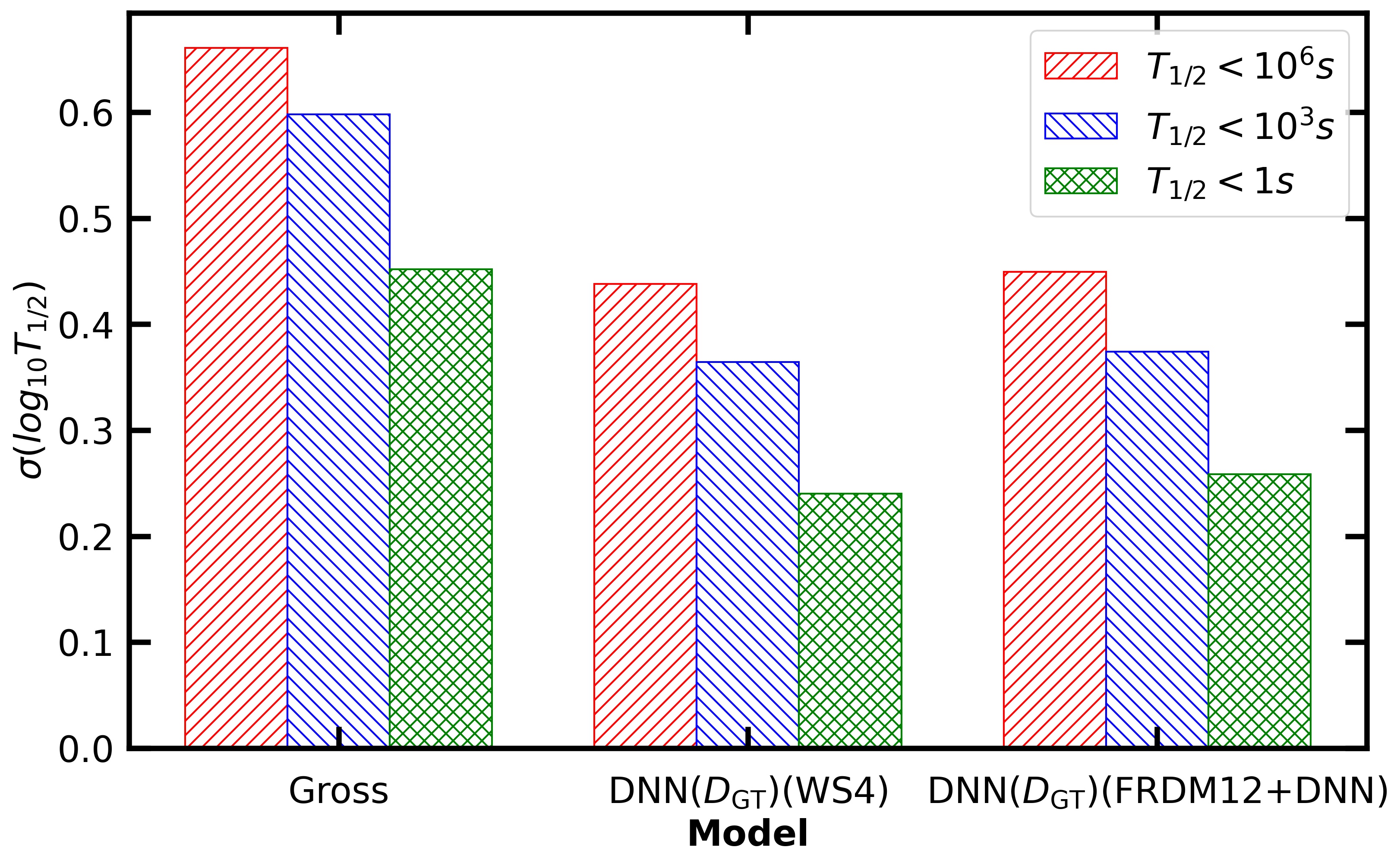}
    \caption{The $\log_{10}$ RMS deviations $\sigma_\lambda$ between experimental data and model predictions, where we show the results for three sets of nuclei with $\beta$-decay half-lives $T_{1/2}\leq 10^6 \, \mathrm{s}$, $T_{1/2}\leq 10^3 \, \mathrm{s}$, and $T_{1/2}\leq 1 \, \mathrm{s}$.}
    \label{fig:beta decay:decay rate rms bar}
\end{figure}

To assess the overall reliability of the neural-network predictions of $\beta$-decay rates, Fig.~\ref{fig:beta decay:decay rate rms bar} presents the logarithmic RMS deviations between the predicted and experimental values. For reference, the corresponding deviations obtained with the Gross theory are also shown.
As shown in Fig.~\ref{fig:beta decay:decay rate rms bar}, the logarithmic RMS deviations decrease for nuclei with shorter half-lives. For nuclei with $T_{1/2}\leq 1~\mathrm{s}$, the deviations are $0.240$ and $0.258$ for the DNN$(D_{\rm GT})(\mathrm{WS4})$ and DNN$(D_{\rm GT})(\mathrm{FRDM12+DNN})$ models, respectively. Thus, both neural-network models predict the $\beta$-decay rates of these nuclei within a factor of two of the experimental values, cf.~$10^{0.258}\approx1.81$. This level of accuracy represents a substantial improvement over the Gross theory and FRDM+QRPA~\cite{M_ller_2003, Marketin_2016}, which yield logarithmic RMS deviations of $0.452$ and $0.409$, respectively.

\begin{figure}
    \centering
    \includegraphics[width=1\linewidth]{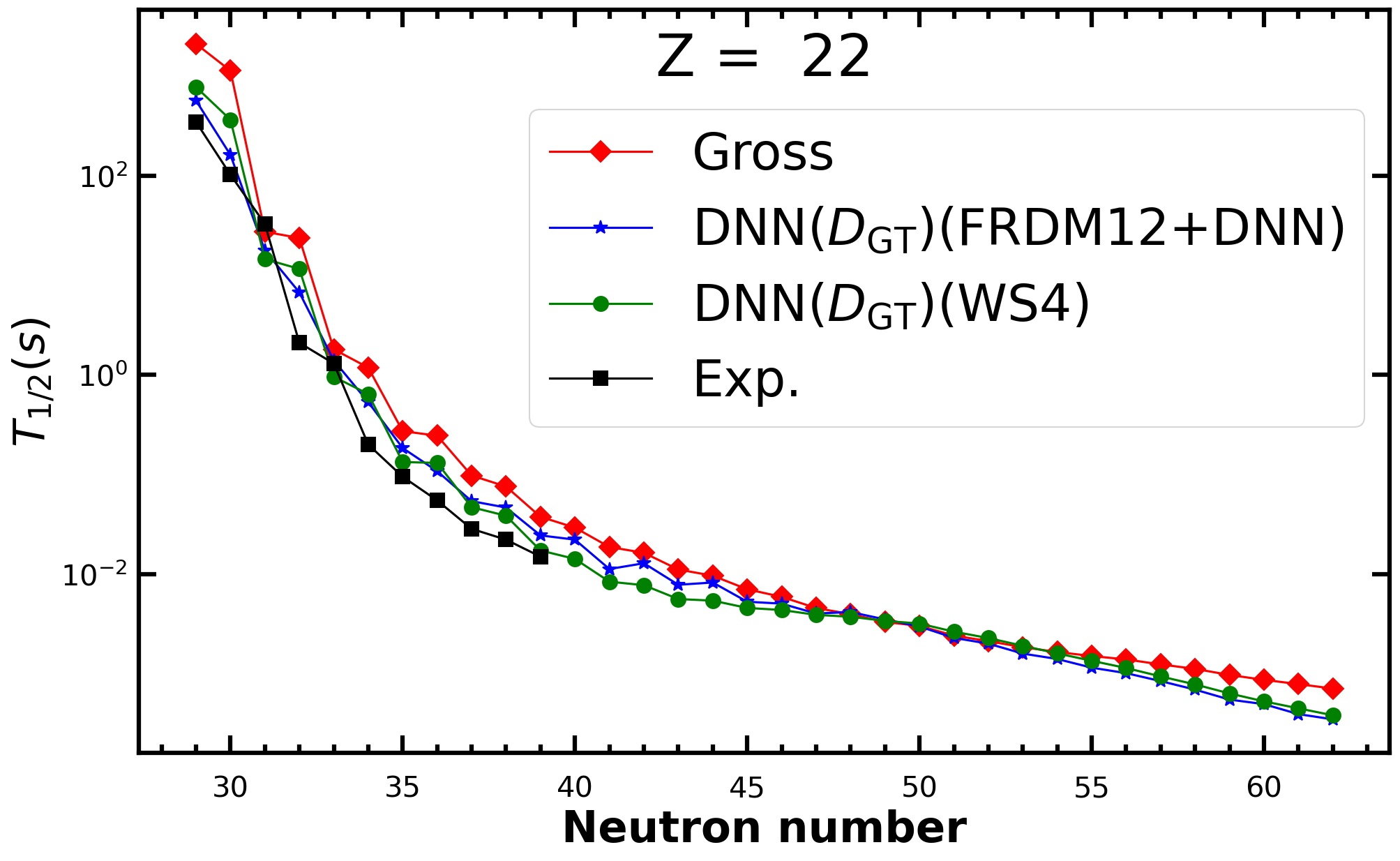}
    \caption{$\beta$-decay half-lives of the Ti ($Z=22$) isotopes. The black curve represents the experimental data from NUBASE2020~\cite{Kondev_2021}. The red curve represents the predictions of the Gross theory with the odd-even mass difference included. The blue and green curves represent the predictions of the trained DNN$(D_{\rm GT})(\mathrm{FRDM12+DNN})$ and DNN$(D_{\rm GT})(\mathrm{WS4})$ models, respectively.}
    \label{fig:beta decay:decay rate_Z_22}
\end{figure}

Investigating the detailed properties in different regions of the nuclear chart.
It is seen that, for some isotopic chains, the Gross theory underestimates the $\beta$-decay rates and consequently overestimates the corresponding half-lives, as illustrated in Fig.~\ref{fig:beta decay:decay rate_Z_22}. For the Ti ($Z=22$) isotopes, the half-lives predicted by the neural-network models are generally shorter than those predicted by the Gross theory. They are therefore in better agreement with the experimental data. Thus, the neural-network refinement improves the predictive accuracy for this isotopic chain.

\begin{figure}
    \centering
    \includegraphics[width=\linewidth]{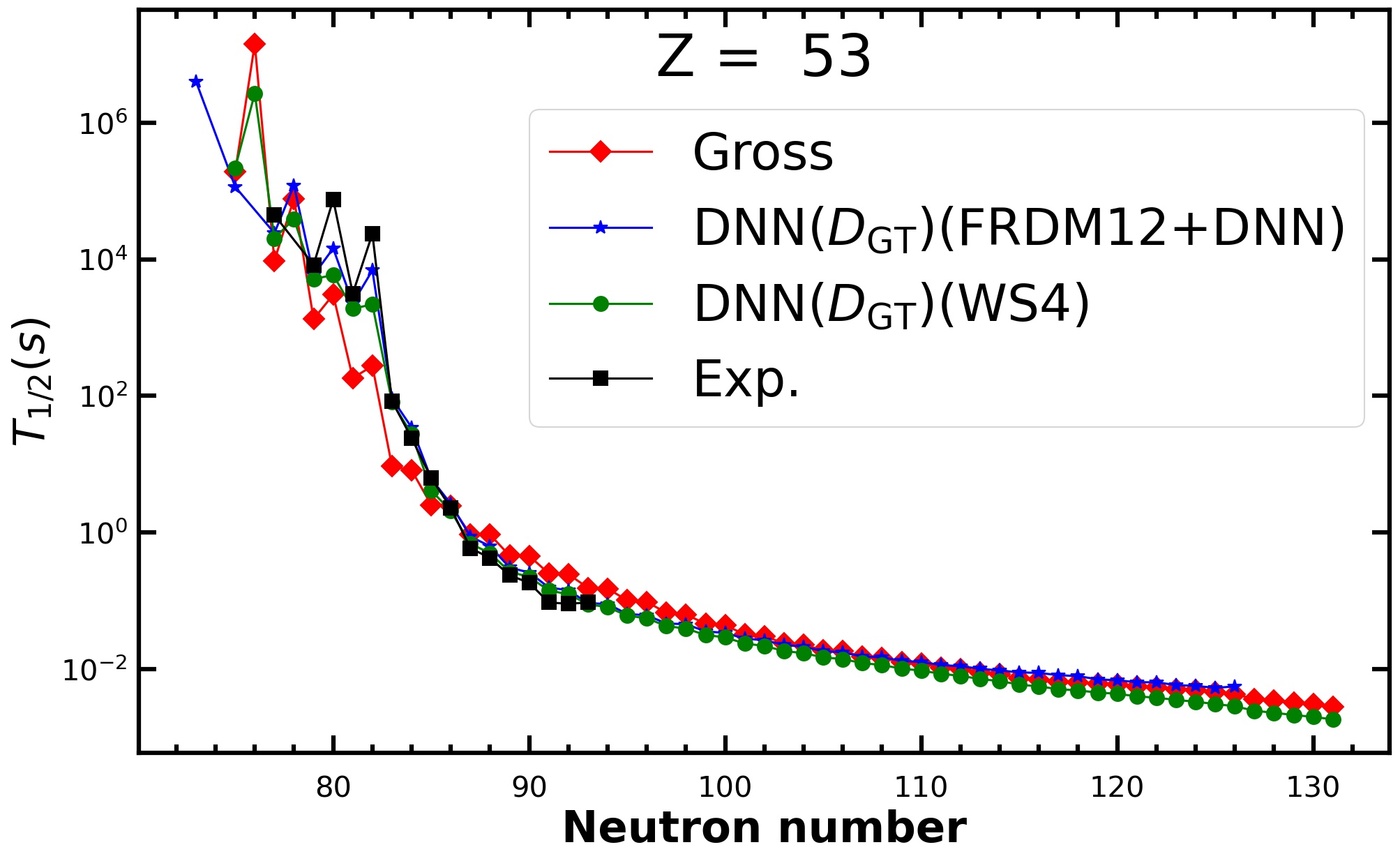}
    \caption{Same as Fig.~\ref{fig:beta decay:decay rate_Z_22}, but for the I ($Z=53$) isotopes. }
    \label{fig:beta decay:decay rate_Z_53}
\end{figure}

For other isotopic chains, the Gross theory underestimates the $\beta$-decay half-lives of the lighter isotopes while overestimating those of the heavier isotopes, as shown in Fig.~\ref{fig:beta decay:decay rate_Z_53}. For the I ($Z=53$) isotopes, the neural-network models reduce the deviations for most nuclei, regardless of whether the Gross theory underestimates or overestimates their half-lives. This result demonstrates that the neural-network refinement can improve the predictions in both cases.

\begin{figure}
    \centering
    \includegraphics[width=\linewidth]{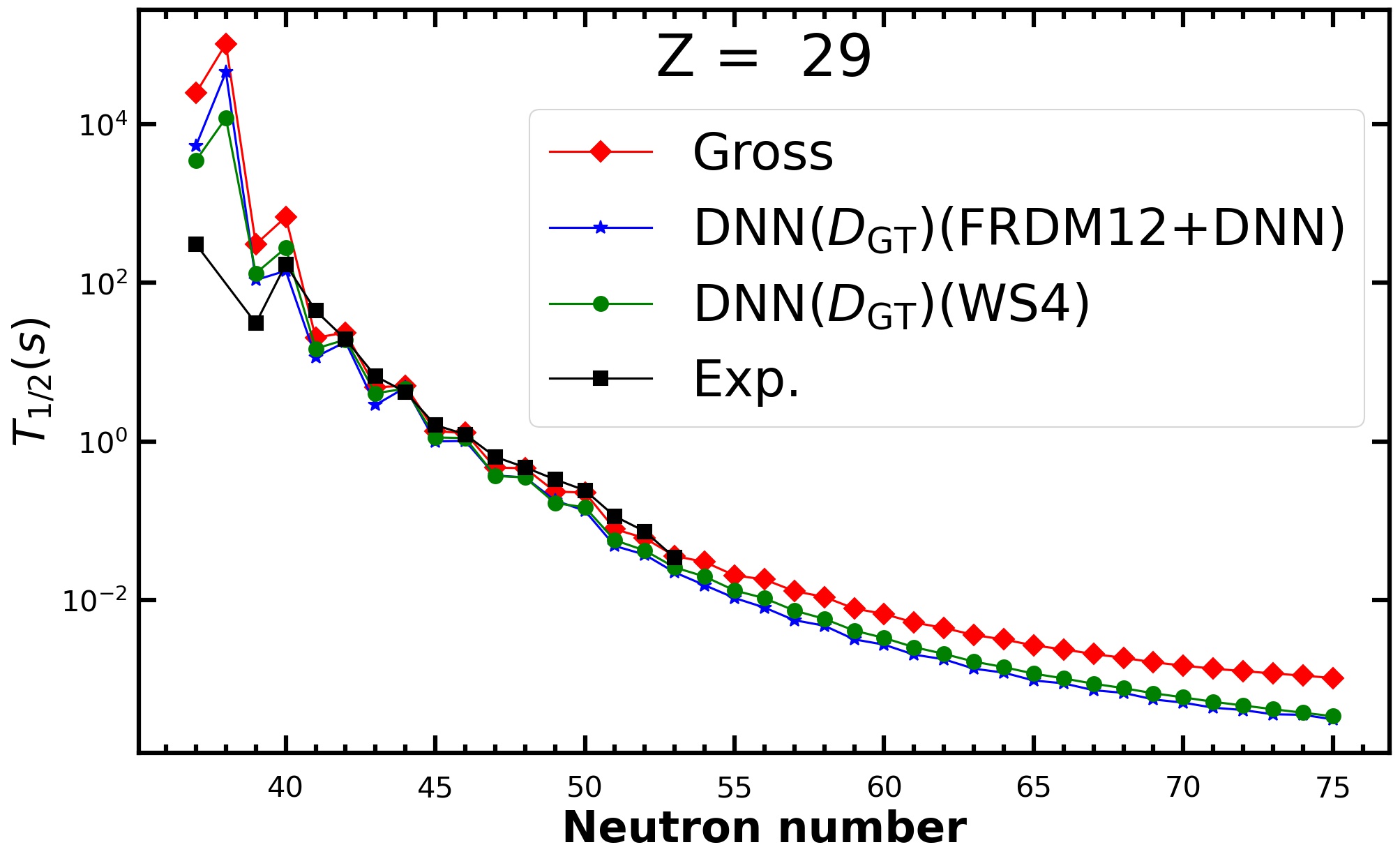}
    \caption{Same as Fig.~\ref{fig:beta decay:decay rate_Z_22}, but for the Cu ($Z=29$) isotopes. }
    \label{fig:beta decay:decay rate_Z_29}
\end{figure}

Nevertheless, the neural-network refinement may also produce less accurate predictions than the Gross theory for some nuclei. For example, for the Cu ($Z=29$) isotopes shown in Fig.~\ref{fig:beta decay:decay rate_Z_29}, the predictions for nuclei with $47\leq N\leq52$ become less accurate after training. The Gross theory already underestimates the half-lives of these nuclei, and the neural-network models further reduce the predicted half-lives, thereby increasing the deviations from the experimental data. In total, the deviations for $217$ and $209$ nuclei predicted by the DNN$(D_{\rm GT})(\mathrm{FRDM12+DNN})$ and DNN$(D_{\rm GT})(\mathrm{WS4})$ models, respectively, are larger than the corresponding deviations obtained with the Gross theory with respect to the experimental data. These nuclei account for $27\%$ and $26\%$ of the full dataset, respectively, indicating room for further improvement in the present neural-network models.

In neutron-rich regions of the isotopic chains considered, the $\beta$-decay half-lives predicted by the DNN$(D_{\rm GT})(\mathrm{WS4})$ model are generally shorter than those predicted by the original Gross theory. Because both calculations employ the WS4 model to determine the $Q$ values, the differences between their predictions arise solely from the modified values of $D_{\rm GT}$. For example, for the Cu isotopes shown in Fig.~\ref{fig:beta decay:decay rate_Z_29}, the half-life ratio
$\frac{T_{1/2}(\rm Gross)}{T_{1/2}(\rm DNN(D_{\rm GT})(\rm WS4))}$
reaches $3.03$ for $^{104}\mathrm{Cu}$. This result indicates that the neural-network refinement systematically increases the predicted $\beta$-decay rates, and hence reduces the predicted half-lives, in the neutron-rich region relative to the original Gross theory.

\subsection{$\beta$-delayed neutron emission probability}
\label{section: beta delayed neutron emission probability}

After assessing the accuracy of the neural-network models in predicting $\beta$-decay rates, we examine their performance in predicting $\beta$-delayed neutron emission probabilities. Newly available experimental data from Ref.~\cite{Tolosa_Delgado_2025}, which were not included in either the training or validation set, are also used to evaluate the extrapolation capability of the models.

\begin{figure}
    \centering
    \includegraphics[width=\linewidth]{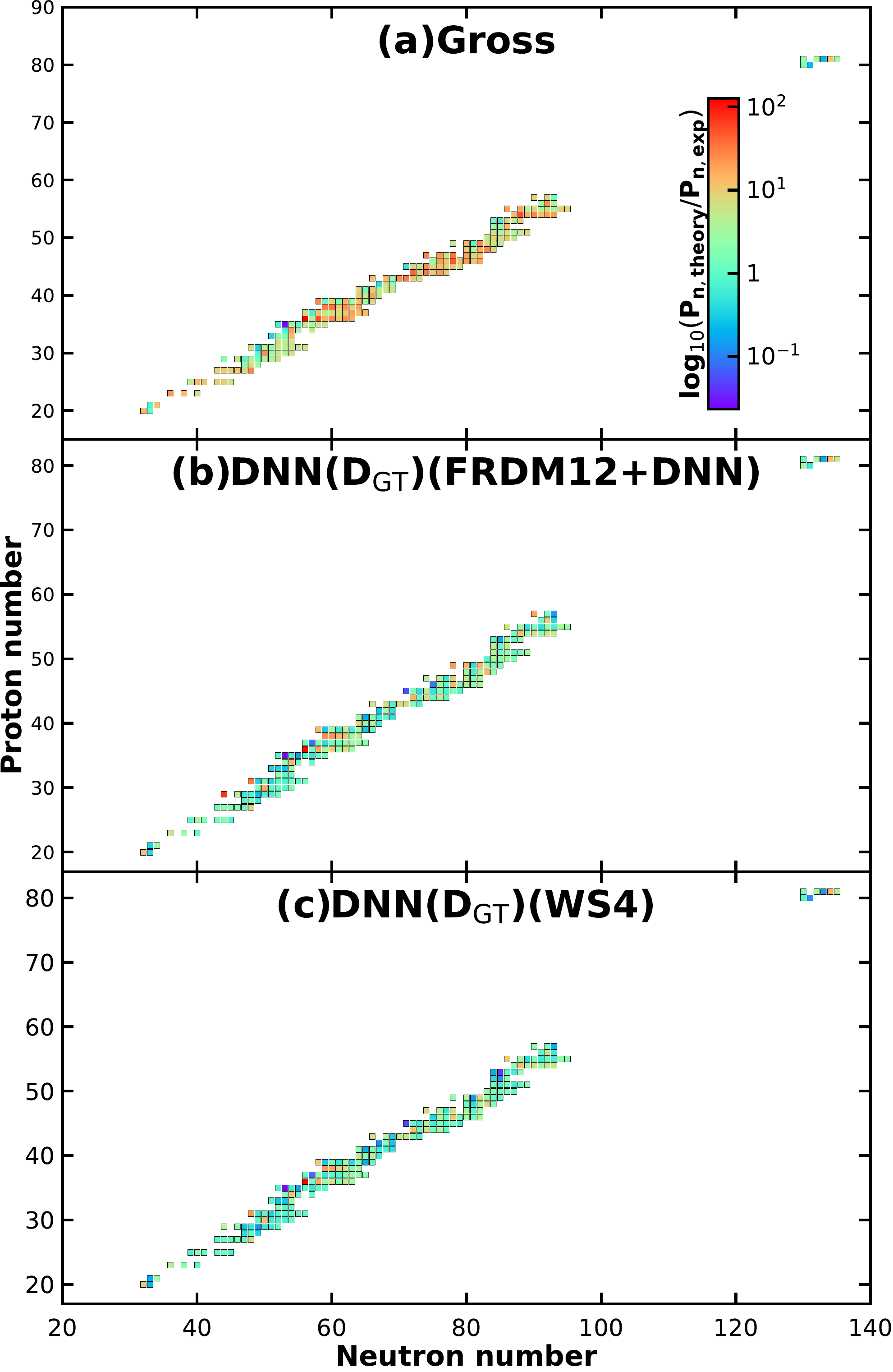}
    \caption{Differences of $\log_{10}(P_{n})$ between experimental data and theoretical predictions for (a) Gross theory, (b) DNN$(D_{\rm GT})(\rm FRDM12+DNN)$, and (c) DNN$(D_{\rm GT})(\rm WS4)$.}
    \label{fig:beta decay:p1n.pdf}
\end{figure}
 
Most of the available experimental data on $\beta$-delayed neutron emission correspond to nuclei with $20\leq Z\leq57$, with only a few data points available for $Z=80$ and $81$, as shown in Fig.~\ref{fig:beta decay:p1n.pdf}(a). Figure~\ref{fig:beta decay:p1n.pdf}(a) presents the logarithmic differences between the experimental $P_n$ values and the predictions of the Gross theory. Panels (b) and (c) show the corresponding differences for the DNN$(D_{\rm GT})(\mathrm{FRDM12+DNN})$ and DNN$(D_{\rm GT})(\mathrm{WS4})$ models, respectively.
These results show that $48.3\%$ and $45.5\%$ of the nuclei predicted by the DNN$(D_{\rm GT})(\mathrm{WS4})$ and DNN$(D_{\rm GT})(\mathrm{FRDM12+DNN})$ models, respectively, have logarithmic differences in $P_n$ within the range $-0.3$ to $0.3$ ($10^{0.3}\approx2.00$). By comparison, only $43.1\%$ of the nuclei predicted by the original Gross theory fall within this range. Thus, the neural-network refinement improves the overall accuracy of the Gross-theory predictions for $\beta$-delayed neutron emission probabilities, although the improvement is less pronounced than that obtained for the $\beta$-decay rates.

\begin{figure}
    \centering
    \includegraphics[width=\linewidth]{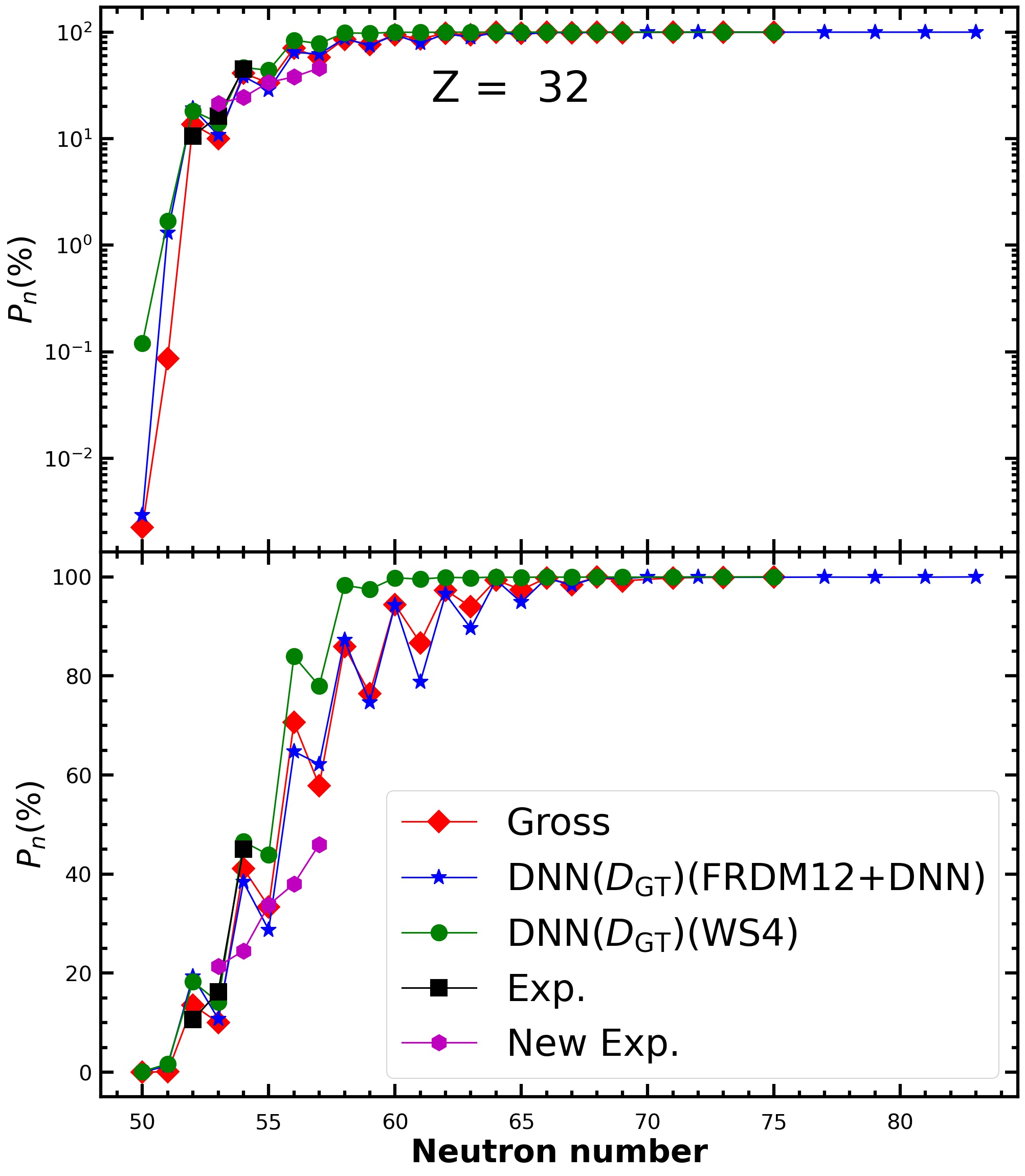}
    \caption{$\beta$-delayed neutron emission probability $P_{n}$ of the Ge ($Z=32$) isotopes. 
    The black curves represent the experimental data~\cite{Birch_2015, Liang_2020}.
    The purple curves represent the new experimental data~\cite{Tolosa_Delgado_2025}, which are not used in the training and validation.
    The red curves represent the results of the Gross theory with the odd-even mass difference included.
    The blue and green curves represent the predictions from the DNN$(D_{\rm GT})(\rm FRDM12+DNN)$ and DNN$(D_{\rm GT})(\rm WS4)$ models, respectively.
    The upper and lower panels show the results on the logarithmic and linear scales, respectively.}
    \label{fig:beta decay:p1n_Z_32}
\end{figure}

\begin{figure}
    \centering
    \includegraphics[width=\linewidth]{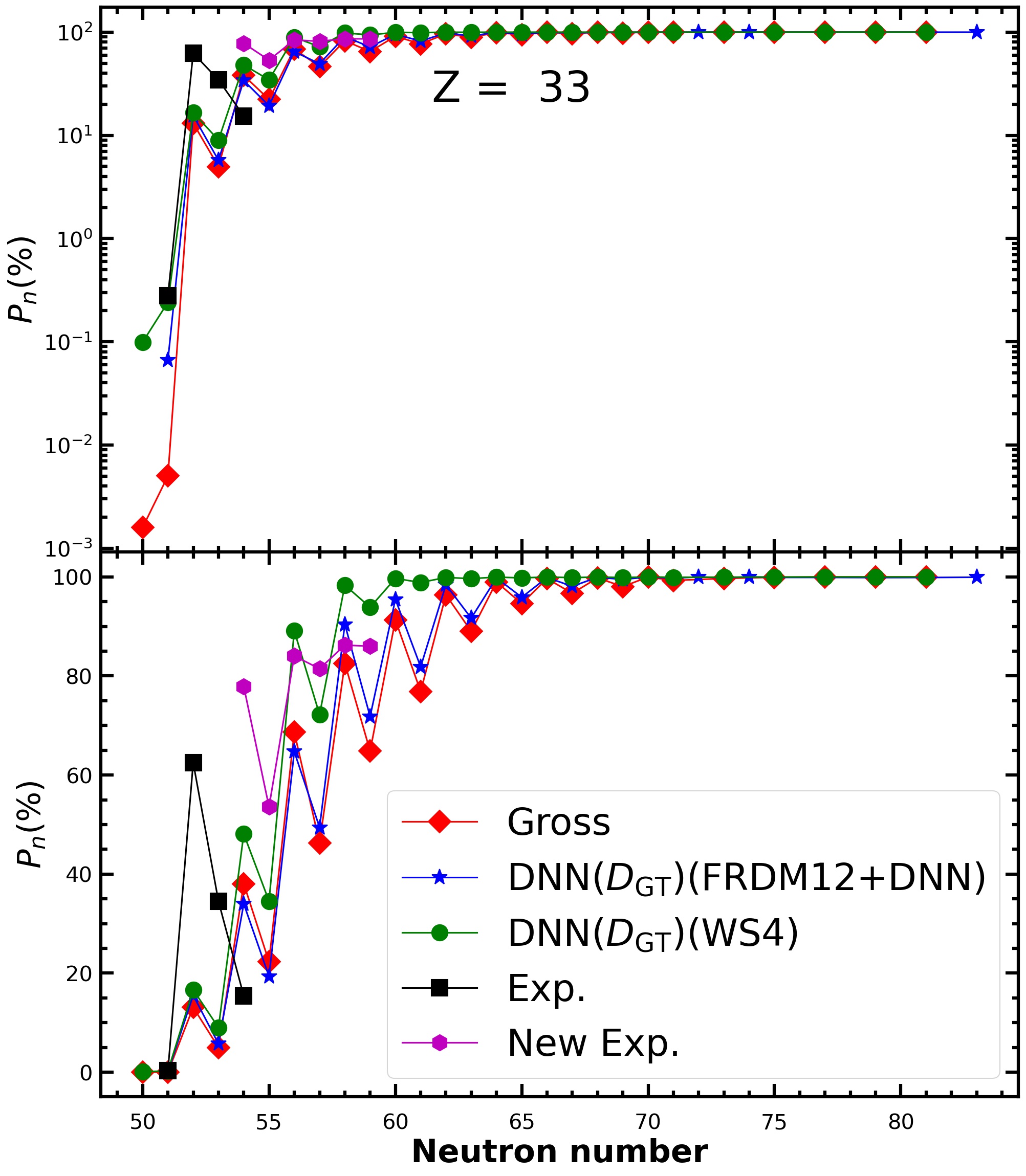}
    \caption{Same as Fig.~\ref{fig:beta decay:p1n_Z_32}, but for the As ($Z=33$) isotopes.}
    \label{fig:beta decay:p1n_Z_33}
\end{figure}
 
\begin{figure}
    \centering
    \includegraphics[width=\linewidth]{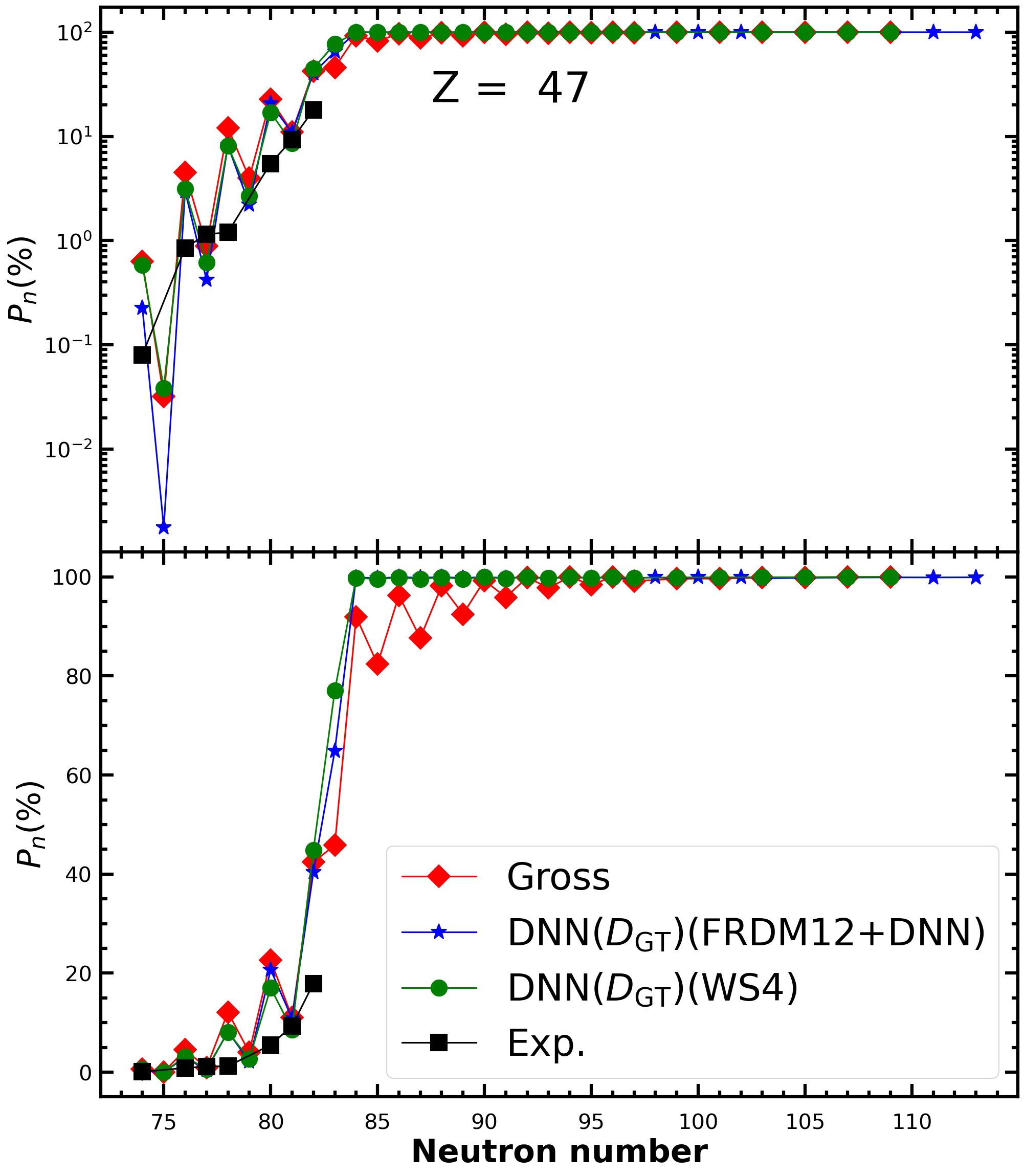}
    \caption{Same as Fig.~\ref{fig:beta decay:p1n_Z_32}, but for the Ag ($Z=47$) isotopes.} 
    \label{fig:beta decay:p1n_Z_47}
\end{figure}
 
\begin{figure}
    \centering
    \includegraphics[width=\linewidth]{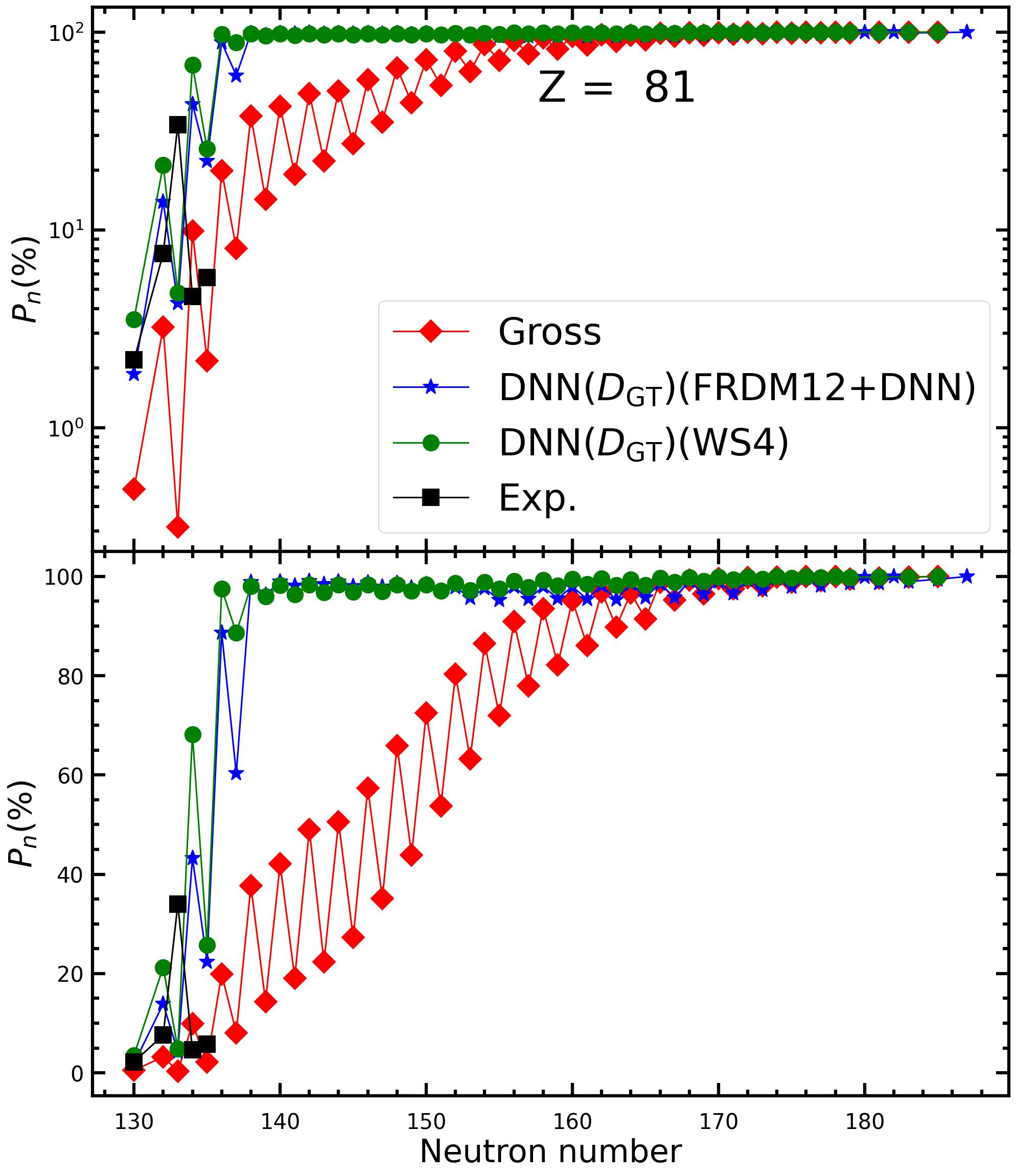}
    \caption{Same as Fig.~\ref{fig:beta decay:p1n_Z_32}, but for the Tl ($Z=81$) isotopes. }
    \label{fig:beta decay:p1n_Z_81}
\end{figure}

To examine the effects of the neural-network refinement on individual isotopic chains, the predicted $P_n$ values for nuclei with $Z=32$, $33$, $47$, and $81$ are presented in Figs.~\ref{fig:beta decay:p1n_Z_32}--\ref{fig:beta decay:p1n_Z_81}. The isotopic chains with $Z=32$ and $33$ are selected because newly reported experimental data are available for these chains~\cite{Tolosa_Delgado_2025}. The isotopic chains with $Z=47$ and $81$ are selected as representative examples of heavier nuclei.

For the Ge ($Z=32$) isotopes shown in Fig.~\ref{fig:beta decay:p1n_Z_32}, both the DNN$(D_{\rm GT})(\mathrm{FRDM12+DNN})$ and DNN$(D_{\rm GT})(\mathrm{WS4})$ models improve the predicted $P_n$ value for the isotope with $N=53$. In the extrapolation region with new experimental data, however, the original Gross theory provides more accurate predictions for the isotopes with $N=55$ and $57$. These results indicate that, despite their overall improvement in predictive accuracy, the neural-network models can produce less accurate predictions for individual nuclei, particularly outside the region covered by the training and validation data.

For the As ($Z=33$) isotopes shown in Fig.~\ref{fig:beta decay:p1n_Z_33}, both neural-network models improve the $P_n$ predictions for the isotopes with $N=52$ and $53$. In the extrapolation region, the DNN$(D_{\rm GT})(\mathrm{FRDM12+DNN})$ model improves the predictions for the isotopes with $57\leq N\leq59$, whereas the DNN$(D_{\rm GT})(\mathrm{WS4})$ model improves those for the isotopes with $55\leq N\leq57$ and $N=59$. These results show that the neural-network refinement can improve the predictions for individual nuclei, including some nuclei in the extrapolation region.

For the Ag ($Z=47$) isotopes shown in Fig.~\ref{fig:beta decay:p1n_Z_47}, both neural-network models yield only modest improvements in the predicted $P_n$ values, and their predictions remain close to those of the Gross theory. The neural-network refinement therefore slightly modifies the Gross-theory predictions without substantially changing the overall trend in $P_n$ along the isotopic chain. Consequently, when the original Gross theory does not reproduce this trend accurately, the present neural-network refinement does not necessarily produce a substantial improvement.

For the Tl ($Z=81$) isotopes shown in Fig.~\ref{fig:beta decay:p1n_Z_81}, both neural-network models improve the predicted $P_n$ values for nuclei with $130\leq N\leq133$. This result demonstrates that the neural-network refinement can also improve the predictions for heavy nuclei. For the Tl isotopes with $136\leq N\leq165$, the $P_n$ values predicted by the Gross theory increase from approximately $10\%$ to nearly $100\%$, exhibiting a zigzag pattern associated with the odd-even effect. In contrast, both neural-network models predict $P_n$ values close to $100\%$ throughout this region, with no pronounced odd-even variation.

Similar behavior is observed in the neutron-rich regions of other isotopic chains. For the isotopes shown in Figs.~\ref{fig:beta decay:p1n_Z_32}--\ref{fig:beta decay:p1n_Z_47}, the DNN$(D_{\rm GT})(\mathrm{WS4})$ model consistently predicts larger $P_n$ values than the Gross theory in the neutron-rich region. For example, for the Ge isotopes shown in Fig.~\ref{fig:beta decay:p1n_Z_32}, the DNN$(D_{\rm GT})(\mathrm{WS4})$ predictions exceed those of the Gross theory for $N\geq55$. The DNN$(D_{\rm GT})(\mathrm{FRDM12+DNN})$ model also predicts larger $P_n$ values than the Gross theory in neutron-rich regions for isotopic chains with relatively large proton numbers, as illustrated by the Ag isotopes in Fig.~\ref{fig:beta decay:p1n_Z_47}. Because the Gross theory and the DNN$(D_{\rm GT})(\mathrm{WS4})$ model employ the same $Q$ values and neutron separation energies $S_n$, the differences between their predictions originate from the neural-network refinement of $D_{\rm GT}$. Overall, relative to the original Gross theory, the neural-network models tend to predict larger $P_n$ values in neutron-rich regions.

\subsection{Evolution of the function $D_{\rm GT}(E)$ over the training}
\label{section: Evolution of the function}

To further examine the effects of the neural network, the functions $D_{\rm GT}$ and $D_{\rm GT}G(E)\Delta E$ are analyzed as functions of the energy $E$ for different nuclei. 
These results provide further insight into how the predicted $\beta$-decay rates and $\beta$-delayed neutron emission probabilities are obtained.

\begin{table}[htbp]
    \centering
    \caption{Predicted $\beta$-decay rates $\lambda$ and $\beta$-delayed neutron emission probabilities $P_n$ for $^{122}$Pd, $^{140}$I, and $^{84}$Ge. The experimental data are taken from Refs.~\cite{Kondev_2021, Birch_2015, Liang_2020}.}
    \label{table: three nuclei}
    \begin{tabular*}{0.495\textwidth}{@{\extracolsep{\fill}} c c c c}
    ~\\
    \hline
    Nucleus & Model configuration & $\lambda$ & $P_n(\%)$ \\
    \hline\hline
    \multirow{4}{*}{$^{122}$Pd}
    & DNN$(D_{\rm GT})(\rm WS4)$ & $1.71$ & $3.75$ \\
    & DNN$(D_{\rm GT})(\rm FRDM12+DNN)$ & $1.22$ & $2.75$ \\
    & Gross theory & $0.69$ & $5.08$ \\
    & Experimental data & $3.59$ & $<2.2$ \\
    \hline
    \multirow{4}{*}{$^{140}$I}
    & DNN$(D_{\rm GT})(\rm WS4)$ & $1.02$ & $4.90$ \\
    & DNN$(D_{\rm GT})(\rm FRDM12+DNN)$ & $0.80$ & $6.11$ \\
    & Gross theory & $0.74$ & $4.90$ \\
    & Experimental data & $1.18$ & $7.88$ \\
    \hline
    \multirow{4}{*}{$^{84}$Ge}
    & DNN$(D_{\rm GT})(\rm WS4)$ & $0.83$ & $18.26$ \\
    & DNN$(D_{\rm GT})(\rm FRDM12+DNN)$ & $0.67$ & $19.28$ \\
    & Gross theory & $0.89$ & $13.57$ \\
    & Experimental data & $0.73$ & $10.60$ \\
    \hline
    \end{tabular*}
\end{table}
\begin{figure}
    \centering
    \includegraphics[width=\linewidth]{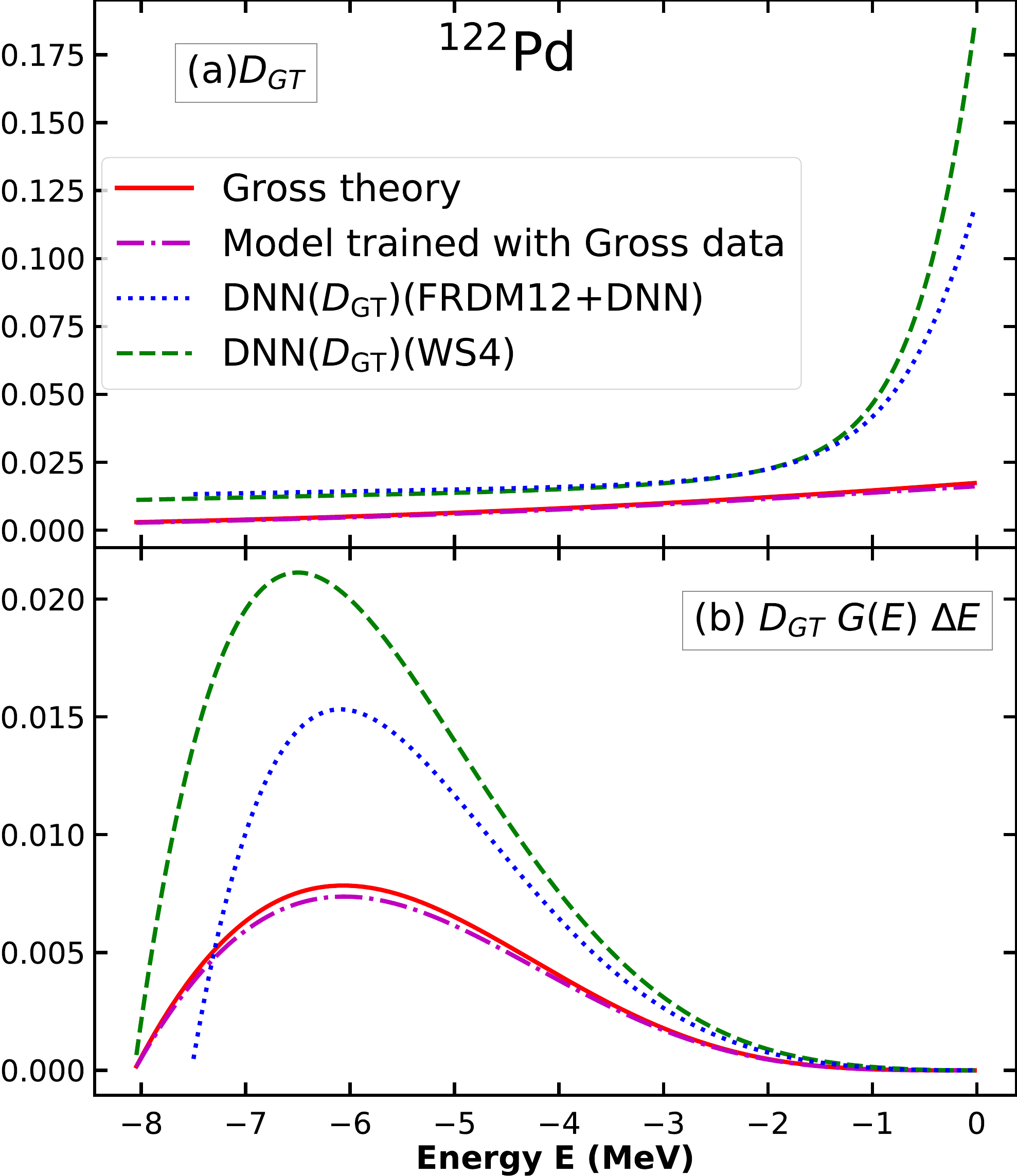}
    \caption{$D_{\rm GT}$ and $D_{\rm GT}G(E)\Delta E$ as functions of the energy $E$ for $^{122}$Pd. 
    The upper panel (a) shows the predicted $D_{\rm GT}$, whereas the lower panel (b) shows the corresponding $D_{\rm GT} G(E)\Delta E$. 
    The red curves represent the Gross-theory predictions. 
    The purple curves represent the predictions of the pre-trained model described in Sec.~\ref{Pre-training using the theoretical formula}. 
    The blue and green curves represent the predictions of the DNN$(D_{\rm GT})(\rm FRDM12+DNN)$ and DNN$(D_{\rm GT})(\rm WS4)$ models, respectively.}
    \label{fig:beta decay:no integral 46_76}
\end{figure}
\begin{figure}
    \centering
    \includegraphics[width=\linewidth]{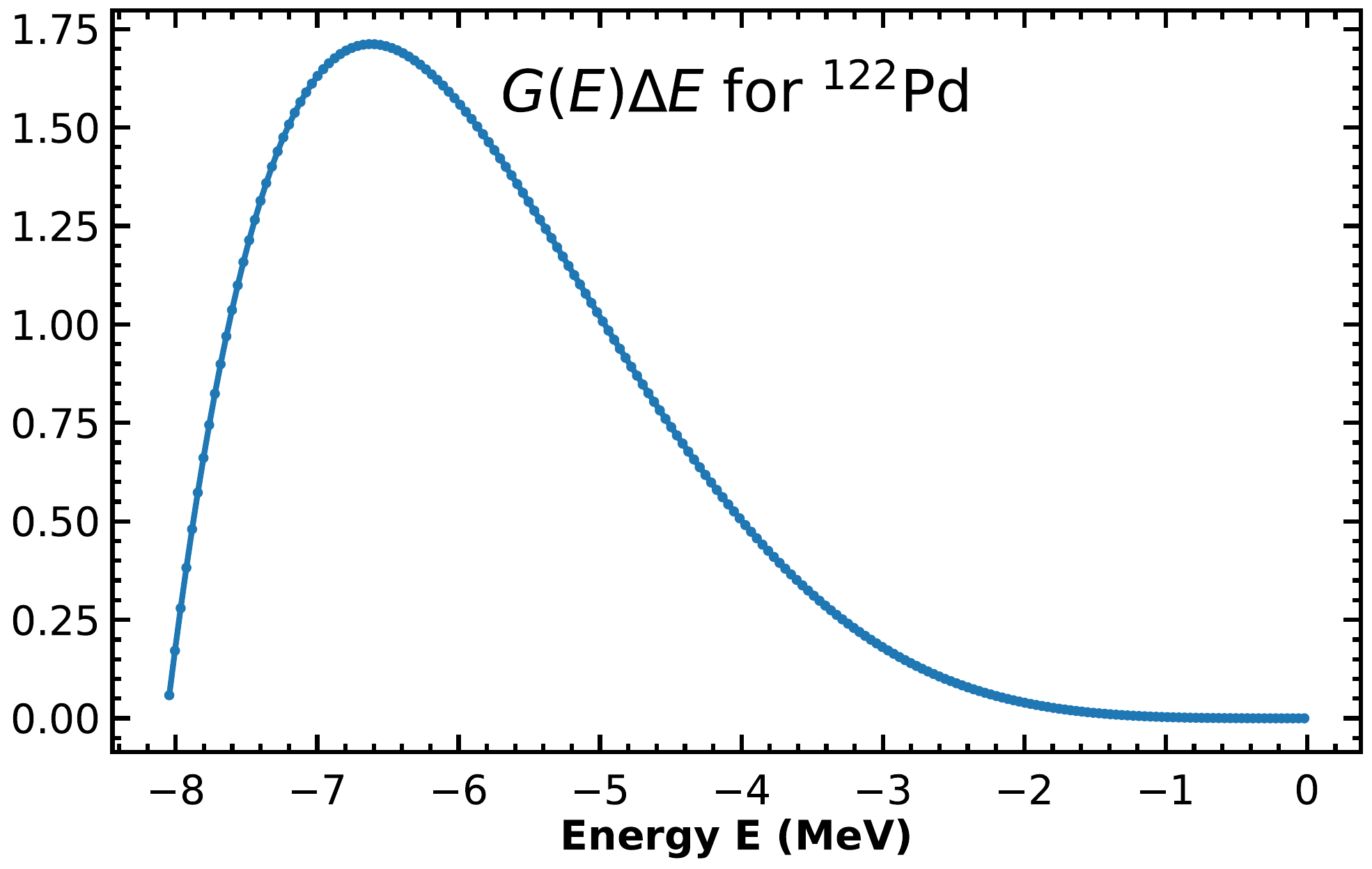}
    \caption{$G(E)\Delta E$ over energy $E$ for the nucleus $^{122}$Pd. }
    \label{fig:beta decay:no integral 46_76_ffunc}
\end{figure}

Table~\ref{table: three nuclei} presents the predicted $\beta$-decay rates and $\beta$-delayed neutron emission probabilities for three representative nuclei, $^{122}$Pd, $^{140}$I, and $^{84}$Ge. For all three nuclei, the DNN models yield $\beta$-decay rate predictions that are in better agreement with the experimental data than those of the Gross theory. For the $\beta$-delayed neutron emission probabilities, the DNN models provide better agreement with the experimental data for $^{122}$Pd and $^{140}$I, whereas they yield poorer agreement for $^{84}$Ge. Further details are discussed below.

Figure~\ref{fig:beta decay:no integral 46_76}(a) and (b) show examples of the functions $D_{\rm GT}$ and $D_{\rm GT}G(E)\Delta E$ for the nucleus $^{122}$Pd, respectively. 
Results from the original Gross theory, the pre-trained DNN model, DNN$(D_{\rm GT})(\mathrm{FRDM12+DNN})$, and DNN$(D_{\rm GT})(\mathrm{WS4})$ are plotted together in this figure for comparison. 
In addition, Fig.~\ref{fig:beta decay:no integral 46_76_ffunc} shows the function $G(E)\Delta E$ for the same nucleus as a reference. 
It is seen in Fig.~\ref{fig:beta decay:no integral 46_76}(a) that the largest differences in $D_{\rm GT}$ occur in the region near $E=0$. 
This is because $G(E)\Delta E$ approaches zero as $E$ approaches $0$, as shown in Fig.~\ref{fig:beta decay:no integral 46_76_ffunc}. 
Therefore, even when $D_{\rm GT}$ becomes relatively large near $E=0$, the corresponding value of $D_{\rm GT}G(E)\Delta E$ changes only slightly after multiplication by $G(E)\Delta E$, as shown in Fig.~\ref{fig:beta decay:no integral 46_76}(b).
This behavior is found to be common for most nuclei.

\begin{figure}
    \centering
    \includegraphics[width=\linewidth]{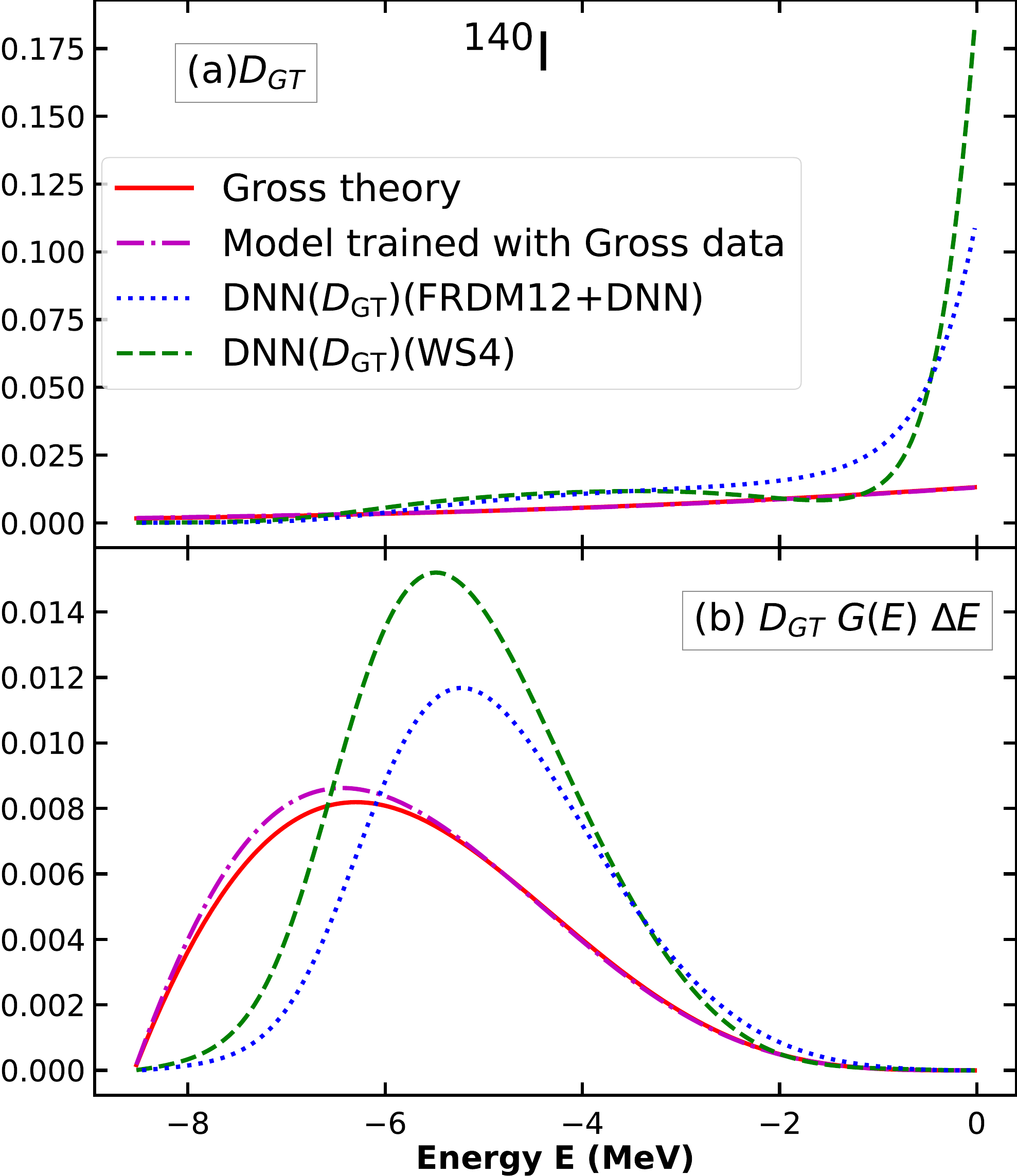}
    \caption{Same as Fig.~\ref{fig:beta decay:no integral 46_76}, but for the nucleus $^{140}$I.} 
    \label{fig:beta decay:no integral 53_87}
\end{figure}

\begin{figure}
    \centering
    \includegraphics[width=\linewidth]{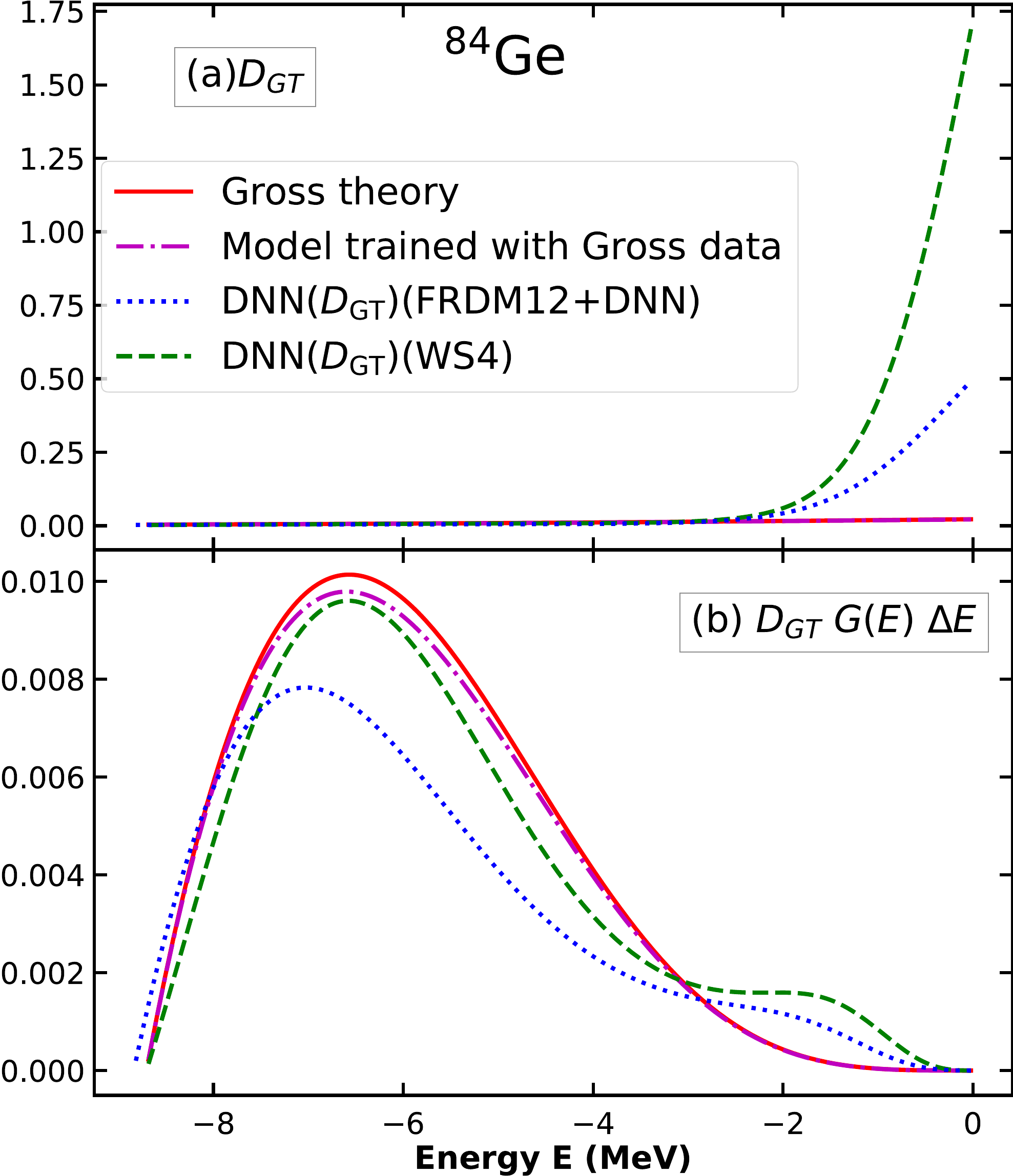}
    \caption{Same as Fig.~\ref{fig:beta decay:no integral 46_76}, but for the nucleus $^{84}$Ge.} 
    \label{fig:beta decay:no integral 32_52}
\end{figure}

We also show the functions $D_{\rm GT}$ and $D_{\rm GT}G(E)\Delta E$ for the nucleus $^{140}$I and $^{84}$Ge in Figs.~\ref{fig:beta decay:no integral 53_87} and \ref{fig:beta decay:no integral 32_52}, respectively.
It is also seen that, for $D_{\rm GT}G(E)\Delta E$, the red and purple curves overlap closely, as shown in Figs.~\ref{fig:beta decay:no integral 46_76}, \ref{fig:beta decay:no integral 53_87}, and \ref{fig:beta decay:no integral 32_52}. 
Since the purple curves represent the pre-trained model, which is trained only using data generated by the Gross theory, this agreement demonstrates that the pre-trained model can accurately reproduce the Gross-theory predictions.

For most nuclei, the shapes of $D_{\rm GT}G(E)\Delta E$ predicted by the DNN$(D_{\rm GT})(\rm WS4)$ and DNN$(D_{\rm GT})(\rm FRDM12+DNN)$ models are similar to those obtained from the Gross theory, as shown in Fig.~\ref{fig:beta decay:no integral 46_76}. 
The main difference is the peak magnitude.
When the Gross theory underestimates the $\beta$-decay rate $\lambda$, the two neural-network models increase the peak magnitude of $D_{\rm GT}G(E)\Delta E$, as shown in Figs.~\ref{fig:beta decay:no integral 46_76}(b) and \ref{fig:beta decay:no integral 53_87}(b), thereby increasing $\lambda$. 
Conversely, when the Gross theory overestimates $\lambda$, the neural-network models decrease the peak magnitude, as shown in Fig.~\ref{fig:beta decay:no integral 32_52}(b), thereby reducing $\lambda$.


Moreover, for some nuclei, the shapes of $D_{\rm GT}G(E)\Delta E$ predicted by the DNN$(D_{\rm GT})(\rm WS4)$ and DNN$(D_{\rm GT})(\rm FRDM12+DNN)$ models differ from those obtained with the Gross theory.
For example, as shown in Fig.~\ref{fig:beta decay:no integral 53_87}, the peak of $D_{\rm GT}G(E)\Delta E$ for $^{140}$I is shifted to the right in the DNN$(D_{\rm GT})(\rm WS4)$ and DNN$(D_{\rm GT})(\rm FRDM12+DNN)$ models. 
For $^{84}$Ge, shown in Fig.~\ref{fig:beta decay:no integral 32_52}, the two neural-network models predict two peaks. 
The additional, smaller peak relative to the Gross-theory curve appears near $E=0$.

These changes arise because the functions must simultaneously reproduce $\lambda$ and $\lambda_{sn}$ in Eq.~\eqref{eq: pn numerator 2}. 
Since $\lambda_{sn}$ is evaluated over the energy range from $E=-Q+S_{1n}$ to $E=0$, it is particularly sensitive to the region near $E=0$. 
Therefore, when $\lambda_{sn}$ is underestimated, $D_{\rm GT}$ increases rapidly near $E=0$, which may shift the peak of $D_{\rm GT}G(E) \Delta E$ toward $E=0$, as shown in $^{140}$I. 

However, this modification does not necessarily improve the predicted $P_n$ value for every nucleus. For $^{84}$Ge, the additional peak predicted by the DNN models may increase the strength in the energy region relevant to $\lambda_{sn}$. Consequently, both DNN models predict larger $\lambda_{sn}$ values than the experimental value, which leads to an overestimation of $P_n$, even though the predicted $\beta$-decay rates are closer to the experimental value than those obtained with the Gross theory.
In particular, the DNN$(D_{\rm GT})(\rm WS4)$ and DNN$(D_{\rm GT})(\rm FRDM12+DNN)$ models predict $P_n$ values of $18.26\%$ and $19.28\%$, respectively, compared with the experimental value of $10.60\%$.
This result illustrates that the neural-network refinement may overcorrect the strength distribution in the neutron-emission window for individual nuclei.

\section{Summary and Perspectives}
\label{Conclusions and Perspectives}

In the present study, unified deep neural network (DNN) models have been developed to study the $\beta$-decay rates and $\beta$-delayed neutron emission probabilities based on the Gross theory. 

For the $\beta$-decay neural network model, a simplified form of the Gross theory equation, including the even-odd mass-difference contribution, is developed. 
The logarithmic RMS deviations of the $\beta$-decay rates predicted by the simplified and complete Gross-theory formulations are $0.567$ and $0.538$, respectively. 
Thus, the simplified formulation does not significantly reduce the predictive accuracy and is adopted in this model.

Among the ten model configuration sets used to train the $\beta$-decay neural network, two of them are selected for detailed analysis. 
One uses the WS4 mass model to calculate the $\beta$-decay $Q$ values and neutron separation energies, whereas the other uses the nuclear masses predicted by the DNN model FRDM12+DNN, trained in the previous work. 
For the thus obtained DNN$(D_{\rm GT})(\rm WS4)$ model, the logarithmic RMS deviations between the predictions and experimental data are reduced from $0.6522$ to $0.4470$ for the training set and from $0.6206$ to $0.4576$ for the validation set. 
For the DNN$(D_{\rm GT})(\rm FRDM12+DNN)$ model, the corresponding deviations are reduced from $0.6522$ to $0.4712$ and from $0.6206$ to $0.4409$, respectively. 
Both models yield logarithmic RMS deviations below $\log_{10}3 \approx 0.477$, corresponding to an RMS prediction-to-experiment ratio of less than a factor of three.

For the $\beta$-decay rates, the logarithmic RMS deviation is reduced from $0.6608$ to $0.4382$ and $0.4495$ for the DNN$(D_{\rm GT})(\rm WS4)$ and DNN$(D_{\rm GT})(\rm FRDM12+DNN)$ models, respectively. 
The predictive performance is better for nuclei with short half-lives. 
For nuclei with $T_{1/2}\leq 1\,\mathrm{s}$, the logarithmic RMS deviations are $0.240$ and $0.258$ for the DNN$(D_{\rm GT})(\rm WS4)$ and DNN$(D_{\rm GT})(\rm FRDM12+DNN)$ models, respectively. 
This accuracy is better than that of existing theoretical models, such as the Gross theory and FRDM+QRPA, which yield logarithmic RMS deviations of $0.452$ and $0.409$, respectively. 
In neutron-rich regions, the DNN$(D_{\rm GT})(\rm FRDM12+DNN)$ model consistently predicts shorter half-lives than the Gross theory.

For the $\beta$-delayed neutron emission probabilities, the logarithmic RMS deviation is reduced from $0.6877$ to $0.5544$ and $0.5742$ for the DNN$(D_{\rm GT})(\rm WS4)$ and DNN$(D_{\rm GT})(\rm FRDM12+DNN)$ models, respectively. 
The improvement in the $P_n$ predictions is less pronounced than that for the $\beta$-decay rates because both the numerator and denominator of $P_n$ are predicted by the trained model, whereas only the numerator is directly constrained during neural-network training. 
In addition, the neural-network models tend to predict higher $P_n$ values in neutron-rich regions than the original Gross theory. 
For most nuclei, the $P_n$ values predicted by the neural-network models increase to approximately $100\%$ more rapidly with increasing neutron number than those predicted by the Gross theory.

It is also noticed that, for several nuclei, the neural-network models yield less accurate predictions of the $\beta$-decay rates and $\beta$-delayed neutron emission probabilities than the original Gross theory, indicating that further improvements to the models are needed.

In future work, the performance of the $\beta$-decay neural-network model can be further optimized through a systematic exploration of different hyperparameter sets.
More suitable hyperparameters may improve the predictive accuracy of the model. 
Using the nuclear masses predicted in previous work, $\beta$-decay rates, and $\beta$-delayed neutron emission probabilities predicted in this study, neural-network models can also be developed for other quantities, such as neutron-capture rates and neutron-capture-induced fission probabilities. 
Their predictive performance can then be compared with that of existing theoretical models, facilitating the development of a more complete and internally consistent database.
After developing neural network models for different nuclear inputs and constructing a consistent database, \textit{r}-process simulations will be performed using this database to obtain the final abundance pattern.

\begin{acknowledgments}
Helpful discussions with Prof. Zhipan Li of Southwest University are gratefully acknowledged.
J. Lee acknowledges the Research Grants Council (RGC) of Hong Kong with grants of General Research Funding (GRF-17312522, GRF-17300625) and the National Natural Science Foundation of China under Grant No.~12525507.
H.L. acknowledges funding from the JSPS Grant-in-Aid under Grants Nos.~26K07063 and 26K01431.
T. N. acknowledges the JSPS Grant-in-Aid for Transformative Research Areas (A) under Grant No. JP25H01558, the JSPS Grant-in-Aid for Scientific Research (S) under Grant No. JP25K24695, the JSPS Grant-in-Aid for Scientific Research (B) under Grant No. JP25K01003, the JSPS Grant-in-Aid for Early-Career Scientists under Grant No. JP24K17057, the JSPS Grant-in-Aid for JSPS Fellows under Grant No. JP25KJ0405, JST ERATO Grant No. JPMJER2304, and JST COI-NEXT Grant No. JPMJPF2221.
\end{acknowledgments}

\bibliography{bib}

\end{document}